\documentclass[
  aps,
  prl,
  reprint,
  nobibnotes,
  superscriptaddress,
  amsmath,
  amssymb,
  floatfix,
  longbibliography
]{revtex4-2}

\usepackage{graphicx}
\usepackage{bm}
\usepackage{booktabs}
\usepackage{xr-hyper}
\usepackage[english]{babel}

\begin{document}

\title{Learning and mitigating non-Markovian noise in quantum processors}

\author{Antoine Brillant}
\email{abrillant@uchicago.edu}
\affiliation{Pritzker School of Molecular Engineering, University of Chicago, Chicago, IL, USA}

\author{Ewout van den Berg}
\affiliation{IBM Quantum, IBM T. J. Watson Research Center, Yorktown Heights, NY 10598, USA}

\author{Kevin C. Smith}
\affiliation{IBM Quantum, IBM T. J. Watson Research Center, Yorktown Heights, NY 10598, USA}

\author{Alireza Seif}
\affiliation{IBM Quantum, IBM T. J. Watson Research Center, Yorktown Heights, NY 10598, USA}

\author{Moein Malekakhlagh}
\affiliation{IBM Quantum, IBM T. J. Watson Research Center, Yorktown Heights, NY 10598, USA}

\date{December 15, 2026}

\begin{abstract}
Noise in current quantum processors often exhibits temporal correlations, posing challenges for benchmarking, error correction, and error mitigation protocols that typically rely on Markovian noise models. Here, we introduce a framework for characterizing and mitigating non-Markovian noise based on a generalized Pauli-Lindblad model that incorporates quasistatic fluctuators associated with individual qubits and their couplings. These fluctuators capture noise sources, such as two-level systems or leakage, whose states remain fixed during a circuit execution but vary from shot to shot. We show that the model can be learned from the decay of Pauli expectation values under repeated gate layers through a scalable fitting procedure. Experiments on the \texttt{ibm\_aachen} processor demonstrate that our model predicts expectation values of observables in noisy quantum circuits more accurately than conventional Markovian models. To further demonstrate the utility of the model, we develop a probabilistic error cancellation protocol based on Neumann series inversion of individual noise sources, achieving improved mitigation accuracy over conventional approaches with only modest additional sampling overhead. Our results establish a practical framework for incorporating temporal noise correlations into the modeling and management of errors in quantum processors.
\end{abstract}

\maketitle

\textit{Introduction} --- Growing evidence shows that the noise on current quantum processors is non-Markovian, i.e., correlated in time. Superconducting qubits often couple to two-level systems (TLS) whose fluctuations vary from shot to shot  \cite{Muller_2019, Klimov_2018, Schl_r_2019, kimErrorMitigationStabilized2025}, and can leak out of their computational subspace for long times \cite{McEwen_2021, eickbusch2026resolvingsuppressingtemporallycorrelated}. Trapped-ion and neutral-atom platforms are subject to similar slow errors originating from thermal motion \cite{steckmann2025errormitigationshottoshotfluctuations, PRXQuantum.3.010334, Shaw_2024}. Such correlations make the decay of Pauli fidelities under repeated gate layers non-exponential \cite{fong2017randomizedbenchmarkingcorrelatednoise, Fogarty_2015, brillantRandomizedBenchmarkingNonMarkovian2025a, brillant2026noisecorrelationsresourcepaulitwirled, Figueroa_Romero_2021}. Furthermore, even when the noise is uncorrelated at the physical level, logical errors in quantum error correction (QEC) experiments can be non-Markovian; circuit-level faults propagate through the syndrome-extraction circuits into errors that are correlated across qubits and QEC rounds \cite{aharonov2026syndromeawaremitigationlogical, kwiatkowski2025constructingapproximatelogicalmarkovian, kumar2026codesigningerrormitigationerror}.

As experiments aim for higher accuracy, these correlations must be accounted for in noise models. This is particularly important for error mitigation protocols such as probabilistic error cancellation (PEC). PEC is a powerful tool to obtain unbiased estimates of observable expectation values on near-term quantum computers \cite{cai_quantum_2023, van_den_berg_probabilistic_2023, temme_error_2017, endo_practical_2018}, but it is limited by the accuracy of the noise model it inverts. A standard approach is to tailor the noise into a Pauli channel via twirling \cite{wallmanNoiseTailoringScalable2016b, PhysRevLett.76.722,knill2004faulttolerantpostselectedquantumcomputation, Kern_2005, Geller_2013} and describe each layer as a sparse Pauli-Lindblad model, learned from the decay of Pauli expectation values under repeated applications of the layer \cite{erhardCharacterizingLargescaleQuantum2019a, van_den_berg_probabilistic_2023,kimEvidenceUtilityQuantum2023, Flammia_2020, Harper_2020}. This approach is scalable and experimentally demonstrated, but assumes that errors in different layers are independent. 

Current PEC experiments handle it partially via post-selection \cite{barron2026observableestimationabsenceclassical} but still invert a Markovian noise model. Non-Markovian noise has been suppressed without a learned model \cite{steckmann2025errormitigationshottoshotfluctuations, 77n6-slpf}, sparse predictive models have been learned \cite{Oda_2026}, and general inversion protocols have been proposed \cite{liu2026nonmarkoviannoisesuppressionsimplified, xieNoiseAgnosticUnbiasedQuantum2026}. However, connecting accessible characterization to tractable inversion on current hardware remains challenging: a generic non-Markovian process has exponentially many parameters \cite{Pollock_2018, whiteDemonstrationNonMarkovianProcess2020a}, and its inverse does not factorize over layers.

\begin{figure*}
    \centering
    \includegraphics[width=\linewidth]{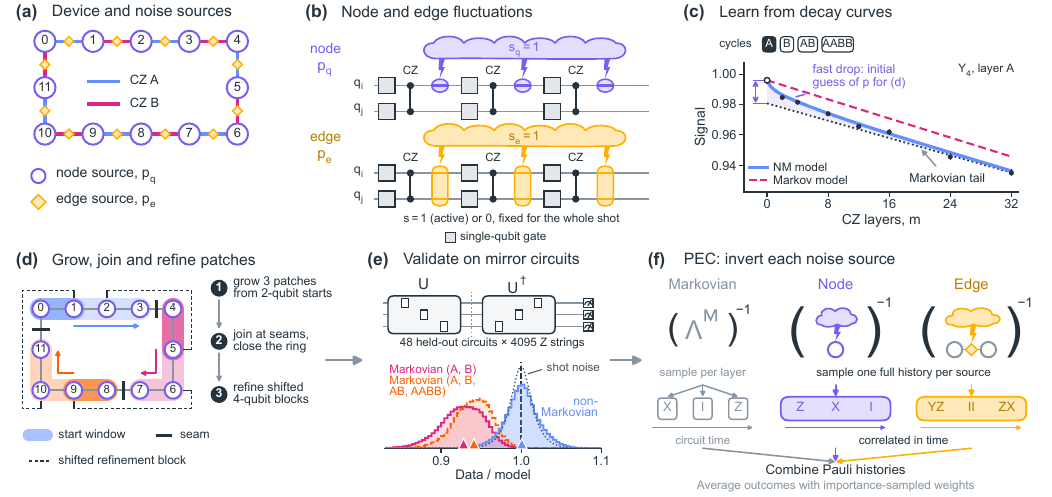}
    \caption{Noise model, learning, validation, and mitigation. (a) A 12-qubit ring of \texttt{ibm\_aachen} and its two CZ gate layers, $A$ (blue) and $B$ (magenta). Each qubit and each edge carries a quasistatic noise source (purple circles and gold diamonds, respectively). (b) In our model, the state $s \in \{0,1 \}$ of each source is fixed for a whole shot and varies from shot to shot, with the source being active ($s=1$) with probability $p$. An active node source adds noise on its qubit after every layer, while an active edge source adds noise on its two qubits after the layers that apply its CZ gate. (c) Illustrative non-exponential learning curve ($Y$ observable on qubit 4 for the $A$ cycle), where the hollow circle at $m=0$ is the measured SPAM factor. Our non-Markovian model (solid line) reproduces the rapid initial drop of the data, while the Markovian model (dashed line) misses it. The drop between the SPAM factor and the exponential fit of the tail (dotted line) gives the initial guess for the fluctuator probabilities. We fit our noise model to the learning curves of four cycles: $A$ and $B$ which repeat a single layer, and the alternating cycles $AB$ and $AABB$. (d) Fitting procedure: three patches are grown in parallel starting from 2-qubit windows, one qubit at a time, and are then joined at seams. The model is finally refined on blocks of four qubits, alternating between two tilings shifted by two qubits (dashed). (e) Held-out validation on 48 mirrored Clifford circuits of depths 10 to 40, none of which are used in the fit. We show the distribution of the ratio between data and model for all 4095 $Z$ observables of each circuit, for our model (blue) and for two standard Markovian models (magenta and orange). The dotted line is the distribution expected for a perfect model, given the shot noise of each observable, and the triangles indicate the medians. (f) PEC: the Markovian part of the noise is inverted layer-by-layer, while we sample one full Pauli history for each node and edge source. The measurement outcomes are then averaged with importance-sampled weights (see End Matter).}
    \label{fig:protocol}
\end{figure*}

In this Letter, we connect these tasks by introducing a minimal, physically motivated extension to the Pauli-Lindblad model. Each qubit and each adjacent pair carry an independent binary fluctuator which is either inactive or active for a whole shot; an active fluctuator adds its own Pauli-Lindblad noise (see Fig.~\ref{fig:protocol}). Our model therefore captures quasistatic noise, which is fixed during a circuit execution, but varies from shot to shot, such as the noise produced by low-frequency TLS, leakage, spurious excitation of the couplers between qubits or the thermal motion of ions and atoms. Conditional on the state of the fluctuators, errors in different layers are independent. It is the average over their unknown states that produces temporal correlations across layers. Furthermore, our model's parameter count is constant with circuit depth and only grows linearly with the number of qubits. We learn this model from Pauli-fidelity decay curves and invert each noise source separately using Neumann sampling \cite{xieNoiseAgnosticUnbiasedQuantum2026} with importance-sampled weights. We finally demonstrate our approach experimentally on a 12-qubit ring on the \texttt{ibm\_aachen} Heron processor, where the learned model predicts held-out circuit observables and improves PEC over state-of-the-art Markovian models.

\textit{Noise model} ---  We consider circuits made of time steps, each defined as a single-qubit gate layer, followed by a layer $\ell$ of CZ gates, applied in parallel on a set of disjoint pairs of adjacent qubits. For each time step, we assume that the noise only depends on the CZ layer, but not on the single-qubit gates. In other words, we treat the single-qubit gates as noiseless and attribute all the noise of a time step to its CZ layer. We model the noise as Pauli channels acting between each time step.  While this model does not correspond to the noise that is generally found on hardware, we can in practice tailor the physical noise to correspond to it via Pauli twirling~\cite{wallmanNoiseTailoringScalable2016b, PhysRevLett.76.722, Geller_2013, Kern_2005, knill2004faulttolerantpostselectedquantumcomputation}.

For Markovian noise, denoted by the superscript $M$, an efficient description~\cite{van_den_berg_probabilistic_2023} models the noise in layer $\ell $ using one- and two-local Pauli-Lindblad generators $P_k$:
\begin{equation}
    \mathcal L_{\ell}^{M} = \sum_{k} \lambda_{\ell, k}^M (\mathcal P_k - \mathcal I), \quad \mathcal P_k(\rho) = P_k \rho P_k,
\end{equation}
where $\lambda_{\ell,k}^M$ are Lindblad rates. The Pauli channel corresponding to this layer is then $\Lambda_{\ell}^M = e^{\mathcal L_\ell^M}$. To capture quasistatic noise, we augment the Pauli-Lindblad model with binary variables that are constant on the scale of a circuit execution. We associate a variable $s_q \in \{0,1\}$ with every qubit $q$, referred to as a node fluctuator, and a variable $s_e \in \{ 0,1 \}$ with every pair, $e$, of qubits coupled by a CZ gate, referred to as an edge fluctuator (see Fig.~\ref{fig:protocol}(a)). Each variable is active with probability $p_q$ and $p_e$, respectively, and the configurations $\mathbf s_q$ and $\mathbf s_e$ remain fixed for a whole circuit execution (see Fig.~\ref{fig:protocol}(b)). Conditional on the random variables $\mathbf s_q$ and $\mathbf s_e$, the noise remains Markovian and is described by the Pauli-Lindblad generator:
\begin{equation}
    \mathcal L_{\ell \vert \mathbf s_q, \mathbf s_e} = \mathcal L_{\ell}^M + \sum_q s_q \mathcal L_q^N + \sum_{e \in E_\ell} s_e \mathcal L_e^E, \label{pPL}
\end{equation}
where $\mathcal L_q^N$ contains excess Pauli-Lindblad generators and rates with support on qubit $q$ and $\mathcal L_e^E$ contains generators and rates with support on the qubits connected by edge $e$. Here we assume that an edge fluctuator only contributes when its corresponding CZ is applied, while a node fluctuator contributes independently of the layer being applied.

This structure is motivated by several physical mechanisms. In the experiment presented in this Letter, node fluctuators can describe qubit noise caused by TLS that switch slowly compared with the duration of a circuit execution \cite{Muller_2019, Schl_r_2019, Klimov_2018, malekakhlagh_unified_inprep}. Moreover, tunable couplers are commonly used to implement two-qubit gates in superconducting circuits \cite{Chen_Qubit_2014, McKay_Universal_2016, Yan_2018, Foxen_Demo_2020, Xu_HighFid_2020, Sung_2021, Stehlik_2021}. Edge fluctuators can represent unintended excitations of these couplers, which shift the frequencies of both connected qubits. Their effect can be particularly pronounced when the coupler is activated to apply a CZ gate. Finally, leakage provides another source of quasistatic errors when a qubit remains outside its computational subspace for the remainder of a shot. We stress, however, that our model is an effective description of quasistatic noise and is not restricted to superconducting qubits or to the mechanisms described above.

Averaging over the unknown fluctuator states correlates errors between layers. Each node and edge has one activation probability and, respectively, $3$ and $15$ Pauli-Lindblad rates. Thus, for a fixed set of gate layers, the parameter count grows linearly with qubit number and is independent of circuit depth. It therefore retains physically motivated spatial and temporal correlations, while remaining scalable.

In our experiment, the circuits act on a ring of $n = 12$ qubits of \texttt{ibm\_aachen}, as shown in Fig.~\ref{fig:protocol}(a). Its two CZ layers correspond to the parallel application of CZ gates between disjoint sets of qubit edges covering the whole ring, with the first index being even, $A = \{ (0,1), (2,3),\dots \}$ and odd $B = \{ (1,2),(3,4), \dots, (n-1,0) \}$. A depth-$d$ circuit therefore consists of $d$ time steps, each defined as a single-qubit gate layer followed by either $A$ or $B$.

\textit{Scalable noise learning and validation} --- The measured learning curves, i.e., the decays of Pauli expectation values under repeated layers, often show a rapid initial drop followed by a slower tail (see Fig.~\ref{fig:protocol}(c)). This rapid decay remains after post-selecting the shots not containing correlated failures on connected qubits, which has been shown to make learning curves for Heron processors look more exponential \cite{barron2026observableestimationabsenceclassical}. We use this non-exponential behavior to learn the fluctuator model using only measurements of $1$- and $2$-local Pauli observables, as for Markovian models. 

The rates of the Pauli-Lindblad model are physically related to the Pauli fidelities, $f_{\ell,b}^M = \frac{1}{2^n} \mathrm{tr}(P_b \Lambda_{\ell}^M(P_b))$ via $f_{\ell,b}^M = \exp(-2 \sum_{k} \lambda_{\ell,k}^M \langle P_k, P_b\rangle)$, where $\langle P_a, P_b\rangle$ denotes the symplectic inner product, which is equal to $1$ when $P_a$ and $P_b$ anti-commute and $0$ otherwise \cite{van_den_berg_probabilistic_2023, malekakhlagh2025efficient}. Therefore, upon knowing the Pauli fidelities, we can solve the above relation to obtain the Lindblad rates. For Markovian noise, we can learn the Pauli fidelities for a given layer $\ell$ by measuring the expectation value of all one- and two-local Pauli observables after repeated applications of the Pauli twirled version of $\ell$. Because CZ layers are self-inverse, $P_b$ returns to itself after two layers. Under Markovian Pauli noise, after an even number $ m$ of layers, the Pauli expectation values decay exponentially:
\begin{equation}
    F_{\ell,b}^M(m) = A_{b} (f^M_{\ell,b} f^M_{\ell,\ell(b)})^{m/2}, \label{eq:markov_CB}
\end{equation}
where $\ell(b)$ labels the Pauli operator $P_b$ propagated through the layer $\ell$ and $A_{b}$ is a state preparation and measurement (SPAM) error factor. We assume that the SPAM errors depend only on the support of $P_b$, i.e., that they are described by generalized depolarizing channels~\cite{chen2026disambiguating}, and we characterize them independently using depth-$0$ circuits. This protocol allows us to learn the geometric mean of the two fidelities $\sqrt{f^M_{\ell,b} f^M_{\ell,\ell(b)}}$. A common choice is to assume that the channels are CZ-covariant, i.e., that $f_{\ell,b}^M = f_{\ell,\ell(b)}^M$, such that the measurements directly determine the common fidelity \cite{van_den_berg_probabilistic_2023, malekakhlagh2026symmetriespaulinoiselindbladian}. In this work, we make this assumption whenever fidelities are not individually determined.

We measure learning curves for four cycles $c \in \{ A, B, AB, AABB \}$ which are applied repeatedly. For a cycle $c$, we denote by $\ell_t$ the layer applied at step $t$ and by $P_{b_t}$ the observable $P_b$ propagated through the first $t$ layers. Because all CZ gates commute and square to the identity, $P_{b_t}$ comes back to $P_b$ after $T_c$ layers, with $T_c = 2$ for $A$ and $B$ and $T_c = 4$ for $AB$ and $AABB$.  Assuming independent fluctuators, the resulting fluctuator-averaged learning curve can be written, for depths $m$ that are multiples of $T_c$, as
\begin{equation}
    F_{c,b}(m) = A_{b} \left(\overline f_{c,b}^M\right)^m \prod_{s \in S_{c,b}} \left[ 1-p_s + p_s \left(\overline f_{c,s,b}\right)^m \right], \label{eq:nmCB_curve}
\end{equation}
where $S_{c,b}$ is the set of node and edge fluctuators that act on the propagated observable during cycle $c$, and the bars denote the geometric means over one period, $T_c$, of the fidelities that act on it. For the Markovian part, $\overline f_{c,b}^M = (\prod_{t = 1}^{T_c} f_{\ell_t, b_t}^M)^{1/T_c}$, and $\overline f_{c,s,b}$ is defined in the same way from $f_{q,b}^N$ for a node fluctuator $s = q$ and from $f_{e,b}^E$ for an edge fluctuator $s = e$. An edge fluctuator only contributes at the steps $t$ at which its CZ gate is applied. When there are no fluctuators ($p_s = 0$), this equation recovers the Markovian one. However, we see that in general, the decay is the sum of multiple exponentials.

Directly fitting Eq.~\eqref{eq:nmCB_curve} is nevertheless a challenge: fluctuator probabilities $p_e$, $p_q$ and their fidelities $f_{q,b}^N$ and $f_{e,b}^E$ enter non-linearly. Furthermore, each fluctuator contributes to several curves, and each learning curve depends on several fluctuators. Finally, the node parameters are shared across layers, and the Markovian parameters for each layer are shared across cycles. We address this high-dimensional, nonconvex problem using a physically informed initialization followed by growing local fits. Implementation details, covering both the 12-qubit ring and more general qubit layouts, are provided in the SM \cite{SM}. 

We first characterize the SPAM factors, $A_{b}$, independently by running depth-0 circuits and divide the measured learning curves by them. To initialize the remaining parameters, we use the separation of timescales between the rapid initial decay and the slower tails observed experimentally for many observables, such as in Fig.~\ref{fig:protocol}(c). We assume $\overline f_{c,q/e,b}^{N/E} \ll \overline f_{c,b}^{M}$, so the slower decay tails are explained by Markovian noise alone. This assumption is only partly justified, and, as we will see next, our fitting procedure does not rely on it. It does, however, provide good initial parameters to be refined in later steps. Within this approximation, the long-depth decay becomes linear in log space:
\begin{equation}
    \log \left( \frac{F_{c, b}(m \gg 1)}{A_{b}} \right)\approx m \log \overline f_{c,b}^M + \sum_{s \in S_{c,b}} \log (1-p_s), \label{eq:tail_approx}
\end{equation}
where the sum is over the node and edge fluctuators, $S_{c,b}$, that affect the fidelity of $P_b$ during cycle $c$. A linear fit to the tails of the learning curves therefore provides an estimate of the Markovian log fidelity from its slope and the combined fluctuator contribution from its intercept. Defining $u_s = \log(1-p_s)$, the equations from all learning curves form an overdetermined linear system in $u_s$, which we solve using bounded least squares. We use the resulting probabilities as initial values for the fluctuators that decay fast enough for this approximation to hold. Since this is not the case for slower fluctuators, we also start the fits from four other regimes of initial parameters (see Table~S1 of the SM \cite{SM}).


We then fit the model on growing patches of qubits, as shown in Fig.~\ref{fig:protocol}(d). For each newly added fluctuator, we start the fits from several regimes of initial parameters. We then join the patches one at a time, and each seam refits only the nearby fluctuators. Finally, we refine the model on blocks of 4 qubits, alternating between two ring tilings shifted by two qubits. For fixed fluctuator parameters, the logarithm of Eq.~\eqref{eq:nmCB_curve} depends linearly on the Markovian parameters. They are therefore determined by linear least squares at each step. The non-linear optimizer therefore only acts on the non-Markovian parameters.

Because the patches are grown independently and in parallel, and because each seam only refits fluctuators that are near it, the number of parameters in each local fit does not grow with the size of the system. The number of parameters and patches grows only linearly with system size, making our fitting protocol scalable.

We learn the fluctuator model from decay curves measured on a $12$-qubit ring of \texttt{ibm\_aachen}. Fig.~S6 in the SM \cite{SM} explicitly shows the learned Pauli-Lindblad rates and fluctuator probabilities. We note that some rates are negative and that, while this may seem unnatural, it was recently shown that negative rates can be physical and are in fact common \cite{seif2026singlesnapshotnonmarkovianitypauli,kattemolleNonMarkovianityInducedPauli2026}.

To validate the predictive ability of the learned noise model, we test it on held-out circuits that were not used to fit its parameters. Specifically, we consider 48 mirrored Clifford circuits of depths $d \in \{10,20,30,40 \}$, generated as follows. For each depth, we first choose $d/2$ CZ layers, which alternate between $A$ and $B$ for 6 circuits and are drawn at random for 6 others. Moreover, each CZ layer is preceded by single-qubit layers in which we apply either $S$ or $H$ on each qubit with equal probability. Finally, the last $d/2$ layers are the inverse of the first half of the circuit, applied layer by layer, so the total circuit implements the identity and every $Z$ observable has an expectation value of 1 in the absence of noise. We use all 4095 $Z$ observables and compare their expectation values with our model's predictions.

We also compare these $Z$ expectation values with the predictions of two Markovian models, which we describe in the SM \cite{SM}. The first one corresponds to the standard procedure, in which a Pauli-Lindblad model is learned from the learning curves of the cycles $A$ and $B$ \cite{van_den_berg_probabilistic_2023, barron2026observableestimationabsenceclassical}. The second is a similar model fitted to the same data as our non-Markovian model, i.e., all four cycles. As is standard, we fit both with a free intercept for each learning curve, and all predictions start from the measured SPAM factors. Following Ref.~\cite{barron2026observableestimationabsenceclassical}, we post-select all data for edge-correlated errors: at the end of every circuit, after the measurements, we apply a slow $X$ gate to every qubit and measure again, discarding shots in which two adjacent qubits failed to flip, which Ref.~\cite{barron2026observableestimationabsenceclassical} calls edge-based post-selection. This technique has been shown to remove part of the non-exponential character of the learning curves and to suppress edge fluctuator errors.

In Fig.~\ref{fig:protocol}(e), we show the ratio between the measured expectation value and each method's prediction for all 4095 $Z$ observables. The median ratio is $1.001 \pm 0.002$ for the non-Markovian model, and $(96.8 \pm 1.0)\%$ of the expectation values are within 5\%. In contrast, the Markovian methods have median ratios of $0.928 \pm 0.003$ and $0.941 \pm 0.002$, with only $(19.8\pm 2.9)\%$ and $(35.0 \pm 3.4)\%$ of the observables within 5\% of the target value of 1. Our model is not exactly at the shot-noise limit, however. The median ratios vary between $0.987 \pm 0.006$ and $1.015 \pm 0.005$ across the depths and the two kinds of layer sequences.

\textit{Probabilistic error cancellation} --- We now turn to implementing PEC to mitigate the non-Markovian noise model learned in the previous section. For Markovian noise, PEC typically involves first computing the quasiprobability distribution corresponding to the inverse noise channel, then sampling and implementing it probabilistically \cite{van_den_berg_probabilistic_2023}. For Pauli-Lindblad noise, this is efficient because the quasiprobabilities factorize across layers, and we can invert each generator independently. For our non-Markovian model, however, this is not the case, so analytically computing the inverse is intractable. Instead of computing the inverse, we build on the proposal of Ref.~\cite{xieNoiseAgnosticUnbiasedQuantum2026} and notice that PEC only requires an efficient way to sample from the inverse distribution. We can do this efficiently by expressing the inverse distribution as a Neumann series \cite{neumann1877untersuchungen}, sampling it independently for each noise source, and reducing the sampling overhead with importance-sampled weights. We defer the detailed description of this technique to the End Matter and focus on the experimental results in the main text.

We implement the experiment on the same $12$-qubit ring on \texttt{ibm\_aachen} as in Fig.~\ref{fig:protocol}. We apply PEC to three of the depth-30 circuits of the validation set, two with alternating and one with random CZ layer sequences. We executed the noise-learning and validation circuits in a single batch, and the PEC experiment in a second batch, which started 8 minutes after the first ended. For each model, we first measure new SPAM factors. Then, for each circuit, the three models run their PEC ensemble sequentially. After each circuit's PEC implementation, we rerun the same circuit without PEC to assess whether the noise has drifted between the validation and PEC steps. With the noise models at hand, we sample Pauli histories and their quasiprobabilities from the non-Markovian model by following the protocol from the End Matter. The Markovian noise inversion of the Pauli-Lindblad models is implemented following the standard protocol \cite{van_den_berg_probabilistic_2023}. For each method, we choose the number of samples such that the statistical error of every observable is about 0.03 for all three models. Each sampled circuit is run with a single shot. Because this experiment compares the Markovian and non-Markovian PEC approaches, we measured the SPAM factors independently for each dataset and divided them out of the expectation values directly.

\begin{figure}
    \centering
    \includegraphics[width=\linewidth]{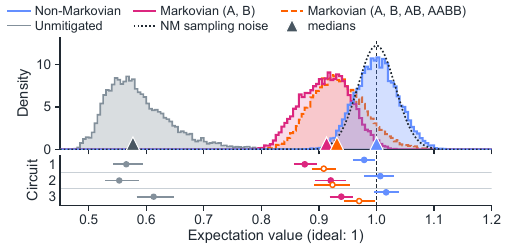}
    \caption{PEC estimates of all 4095 $Z$ observables of three depth-30 mirrored circuits, two with alternating and one with random layer sequences, for our non-Markovian model (blue) and for the Markovian models fitted on the cycles $A$ and $B$ (magenta) and on the four cycles (orange). In the top panel, the grey histogram shows the unmitigated expectation values, obtained by executing the same circuits without PEC right after the non-Markovian PEC ensembles. The dotted line is the distribution expected from the statistical error of the non-Markovian PEC alone, and the triangles indicate the medians. In the bottom panel, the dots and bars show the median and interquartile range over the $Z$ observables of each circuit, where circuit 3 is the one with a random layer sequence. The ideal expectation value is 1 for all observables. All the data are post-selected and divided by SPAM factors measured before each PEC ensemble. The non-Markovian PEC uses 14,132-14,135 samples per circuit, with shot overhead $\gamma^2_{\text{NM}} = 12.7$; the Markovian ones use 9,379 and 10,822 samples, with shot overheads $\gamma^2_{\text{M}} = 8.44$ and 9.74.}
    \label{fig:pec}
\end{figure}

In Fig.~\ref{fig:pec}, we compare the PEC estimates of the three models across all $Z$ observables for the three circuits. All three mitigation approaches clearly improve the estimated expectation values, whose median is $0.577 \pm 0.004$ without mitigation. However, the PEC based on our non-Markovian model is much more accurate: the median of its estimates is $1.000 \pm 0.010$, against $0.913 \pm 0.010$ and $0.931 \pm 0.010$ for the Markovian models. For the three individual circuits that were mitigated, the medians of our estimates are $0.979 \pm 0.017$, $1.007 \pm 0.017$, and $1.017 \pm 0.018$, consistent with the validation of these circuits in the learning experiment. The improvement provided by non-Markovian PEC comes at a cost; its sampling overhead is 12.7, compared with 8.44 and 9.74 for the Markovian approaches, respectively (approximately 1.5 and 1.3 times larger). Including shots discarded during post-selection increases these overheads to 13.92 for non-Markovian PEC and 9.25 and 10.66 for the Markovian approaches, respectively. 

\textit{Conclusion} --- In this Letter, we introduced a noise model that augments the Pauli-Lindblad model with quasistatic fluctuators on every qubit and every edge.  We presented a scalable protocol to learn this model's parameters from the decay of Pauli expectation values under repeated layers. On a 12-qubit ring on \texttt{ibm\_aachen}, the learned model predicts noise on held-out circuits up to depth 40 with greater accuracy than widely used Markovian models. Using a Neumann series inversion of each noise source with importance-sampled weights, we implemented PEC with this model, confirming that our model can successfully mitigate non-Markovian errors on quantum processors.

Our model does not, however, capture the effect of noise correlations on timescales that are shorter or longer than the time taken to implement a single shot. Indeed, while the PEC method that we describe in the End Matter directly applies to such noise, learning a more general model is outside the scope of this work. We suspect that accounting for such correlations would help better model non-Markovian noise on current devices. We leave this as an exciting avenue for future work.

Another interesting direction to explore is the use of our noise model in the context of QEC. Conditional on the fluctuator states, our noise is Markovian and could be converted into a standard detector error model \cite{Gidney_2021, Derks_2025}. However, averaging over the fluctuator states correlates the error mechanisms across syndrome-extraction rounds, whereas detector error models typically assume independent error mechanisms. This therefore requires appropriate modifications to the detector error formalism.

\textit{Acknowledgments} --- We thank Samantha Barron, Brad Mitchell, Su-un Lee, Ilan Rosen, Petar Jurcevic, Sami Rosenblatt, Jerry Tersoff, Maika Takita, and Abhinav Kandala for useful conversations. A.B. acknowledges support of the FRQNT through a doctoral scholarship.

\paragraph*{Data availability.---} The data supporting the findings of this study are available from the authors upon reasonable request.

\bibliography{references}

\pagebreak

\onecolumngrid
\begin{center}
\vspace{0.5cm}
\textbf{\large End Matter}\\
\end{center}
\twocolumngrid

\textit{PEC for temporally correlated Pauli noise} --- For a circuit with layer sequence $\boldsymbol\ell = (\ell_1, \dots, \ell_d)$, the twirled noise acts on each shot as a random Pauli history $\mathbf P = (P_1, \dots, P_d)$, where the $n$-qubit Pauli operator $P_t$ is applied after the $t$-th CZ layer and $\mathbf P$ is sampled from a distribution $Q_{\boldsymbol\ell}(\mathbf P)$. For Markovian noise, $Q^M_{\boldsymbol\ell}(\mathbf P) = \prod_t Q^M_{\ell_t}(P_t)$ factorizes over layers, where $Q^M_\ell$ is the Pauli error distribution of $\Lambda^M_\ell$, whereas a fluctuator, which is active or inactive for the whole shot, correlates the Paulis of different layers. To implement PEC, a random Pauli correction $C_t$ is inserted after each noisy gate layer \cite{van_den_berg_probabilistic_2023, temme_error_2017}. Since Pauli channels compose by multiplication, a circuit with noise history $\mathbf P$ and correction history $\mathbf C$ is effectively subject to the Pauli history $\mathbf C \mathbf P = (C_1 P_1, \dots, C_d P_d)$. To cancel the noise on average, we therefore need to sample $\mathbf C$ from the quasiprobability distribution $\eta_{\boldsymbol{\ell}}$, which represents the inverse of the Pauli history distribution $Q_{\boldsymbol{\ell}}$. The inverse is defined through the convolution:
\begin{equation}
    (Q_{\boldsymbol{\ell}} * \eta_{\boldsymbol{\ell}})(\mathbf P) \equiv \sum_{\mathbf C} Q_{\boldsymbol{\ell}}(\mathbf C \mathbf P) \eta_{\boldsymbol{\ell}}(\mathbf C) = \delta_{\mathbf P, \mathbf I} \label{eq:EM_inverse},
\end{equation}
where $\mathbf I$ is the identity history. In general, $\eta_{\boldsymbol{\ell}}$ has negative entries. We therefore sample from the normalized distribution, $\lvert \eta_{\boldsymbol{\ell}} \rvert/ \gamma$, where $\gamma = \sum_{\mathbf C} \lvert\eta_{\boldsymbol{\ell}}( \mathbf C)\rvert$ and multiply the expectation value by $\gamma \  \mathrm{sign}(\eta_{\boldsymbol{\ell}}(\mathbf C))$. This amounts to an unbiased estimate of the noiseless expectation values, at the cost of a shot overhead of $\gamma^2$.

Pauli-Lindblad generators all commute with one another. Furthermore, each fluctuator and the Markovian contribution are independent from one another. The Pauli history of a shot is therefore the product of independent histories, one for each noise source. The distribution $Q_{\boldsymbol{\ell}}$ is therefore the convolution of the history distributions of the Markovian noise and of the fluctuators, 
\begin{equation}
    Q_{\boldsymbol{\ell}}= Q^M_{\boldsymbol{\ell}} * Q_{\boldsymbol{\ell}}^1 * Q_{\boldsymbol{\ell}}^2 * \cdots
\end{equation}
and its inverse is the convolution of their inverses. This will allow us to sample the inverse histories independently for each source. The Markovian noise inversion has been discussed at length in the literature \cite{van_den_berg_probabilistic_2023} and we therefore do not review it here. Since all fluctuators have the same form, we focus on a single one of them here.

For a given fluctuator, indexed by $s$ with activation probability $p_s$ and with history distribution $Q^s_{\ell}$, the inverse does not factorize across time steps as it would for Markovian noise. Instead, the inverse distribution is in general correlated across time steps. These correlations mean that to fully characterize it, we need to identify the quasiprobabilities associated with each of the $4^{n_s d_s}-1$ distinct Pauli histories, where $n_s$ is the number of qubits on which the fluctuator acts ($1$ for a node, $2$ for an edge) and $d_s$ is the number of layers on which it acts. As the number of time steps grows, this quickly becomes intractable. To solve this challenge, we build on the proposal of Ref.~\cite{xieNoiseAgnosticUnbiasedQuantum2026} and notice that we do not need to fully construct $\eta_{\boldsymbol{\ell}}$. Instead, we only need to sample from it.

\textit{Neumann sampling} --- We first formally express the inverse distribution $\eta^s_{\boldsymbol{\ell}}$ of a fluctuator as a Neumann series. For this, we write its history distribution using two terms $Q_{\boldsymbol{\ell}}^s = (1-p) \delta_{\textbf{I}} + p E$, where $\delta_\textbf{I}$ is concentrated at the identity, and $E$ is a distribution over histories. We stress that $p$ does not have to be the fluctuator probability, and that $E$ does not have to vanish at the identity history. Specific choices of $p$ and $E$ will be discussed below. Defining $E^j * E^{j'} = E^{j+j'}$ and $r = p/(1-p)$, the Neumann series for the inverse distribution is
\begin{equation}
    \eta_{\boldsymbol{\ell}}^s = \frac{1}{1-p} \sum_{j = 0}^{\infty} (-r)^j E^j, \label{eq:inverse_dist_neumann}
\end{equation}
which converges when $p < 1/2$. As was suggested in Ref.~\cite{xieNoiseAgnosticUnbiasedQuantum2026}, one can sample from this series without evaluating it. First, sample the order $j$ from the geometric distribution $\pi(j) = (1-r) r^j$. Second, independently sample $j$ histories from $E$ and compose them. Finally, implement the composed history $\textbf C$ and multiply the measurement outcome by $(-1)^j \gamma_N$ with $\gamma_N = 1/(1-2p)$. This correctly inverts the noise, with a shot overhead $\gamma_N^2$.

Two natural choices for decomposing $Q_{\boldsymbol{\ell}}^s$ exist. The first one is to take $p = p_s$ and $E = E_s$, the history distribution for that fluctuator. In this case, $E_s$ includes the identity distribution, meaning that $p$ could in principle be smaller. The second case, suggested by Ref.~\cite{xieNoiseAgnosticUnbiasedQuantum2026}, yields the smallest possible $p$ by conditioning on an error occurring: $p = p_s (1- E_s(\mathbf{I}))$ is the probability that the fluctuator inserts at least one error. In this case, we take $E = (E_s- E_s(\mathbf{I})\delta_{\textbf{I}})/(1-E_s(\mathbf{I}))$ to be the fluctuator's history distribution, given that at least one error has occurred. The second choice always has a smaller overhead, especially for fluctuators with low rates and large probabilities.

\textit{Improving the sampling overhead} --- For both choices, the sampling procedure is not optimal. Indeed, different orders $ j$ can produce the same sampled history, and thus opposite-signed weights. For instance, with the first choice, the identity history can be sampled with $j=0$ and $j=1$. In these two cases, we multiply the expectation value by weights of equal magnitude and opposite signs, each contributing $\gamma_N$ to the overhead, while the two terms partially cancel in $\lvert \eta_{\boldsymbol{\ell}}^s(\textbf I)\rvert$. The second choice removes this particular case, but the same mechanism can occur for different histories.

Our improved procedure removes this loss for either choice by assigning to each sampled history its net weight, summed over all the orders that could have produced it. In the third step of the protocol, instead of multiplying the measurement outcome by $(-1)^j \gamma_N$, we multiply it by $w(\textbf C) = \eta_{\boldsymbol{\ell}}^s(\boldsymbol{C})/ R(\boldsymbol{C})$, where:
\begin{equation}
    R(\boldsymbol{C}) = \sum_{j=0}^{\infty} \pi(j) E^j(\textbf C)
\end{equation}
is the total probability of sampling $\textbf C$. Both $\eta_{\boldsymbol{\ell}}^s(\boldsymbol{C})$ and $R(\textbf C)$ are simple to evaluate. To do so, we first notice that the importance of each term in Eq.~\eqref{eq:inverse_dist_neumann} decreases with $j$. We can therefore truncate the series at a value of $j$ such that $r^j \lll 1$. Second, to evaluate each term in the series, we notice that, when it is active, the fluctuator applies after each of its layers a Pauli drawn independently from the same distribution $q_s$ over the Paulis of its support. Since composing histories multiplies their Paulis layer by layer, we have $E_s^{j}(\mathbf C) = \prod_P [q_s^{j}(P)]^{n_P(\mathbf C)}$, where $q_s^{j}$ is the $j$-fold convolution of $q_s$ and $n_P(\mathbf C)$ is the number of layers at which $\mathbf C$ applies the Pauli $P$. Each term of the two series therefore only requires the $4$ and $16$ counts $n_P(\mathbf C)$ of the sampled history. For the second choice, where $E$ is $E_s$ without its identity component, we can express $E^j$ as a combination of the $E_k$ with $k \leq j$:
\begin{equation}
    E^j = \frac{1}{(1-E_{s}(\mathbf{I}))^j} \sum_{k\leq j} \binom{j}{k} (-E_s(\textbf I))^{j-k} E_s^k
\end{equation}
and we can therefore evaluate it similarly.

We show in the SM \cite{SM} that, for any fixed decomposition, our method achieves a shot overhead no greater than that of the original Neumann sampling method of Ref.~\cite{xieNoiseAgnosticUnbiasedQuantum2026}.

\end{document}


\title{\texorpdfstring{Supplemental Material for\\
Learning and mitigating non-Markovian noise in quantum processors}
{Supplemental Material for ``Learning and mitigating non-Markovian noise in quantum processors''}}

\author{Antoine Brillant}
\email{abrillant@uchicago.edu}
\affiliation{Pritzker School of Molecular Engineering, University of Chicago, Chicago, IL, USA}

\author{Ewout van den Berg}
\affiliation{IBM Quantum, IBM T. J. Watson Research Center, Yorktown Heights, NY 10598, USA}

\author{Kevin C. Smith}
\affiliation{IBM Quantum, IBM T. J. Watson Research Center, Yorktown Heights, NY 10598, USA}

\author{Alireza Seif}
\affiliation{IBM Quantum, IBM T. J. Watson Research Center, Yorktown Heights, NY 10598, USA}

\author{Moein Malekakhlagh}
\affiliation{IBM Quantum, IBM T. J. Watson Research Center, Yorktown Heights, NY 10598, USA}

\date{December 15, 2026}
\maketitle

In this Supplemental Material, we give more details on the non-Markovian noise model (Sec.~\ref{sm:sec:nm-model}) and on the experiment, including the edge-based post-selection that we apply to all our data (Sec.~\ref{sm:sec:experiment}). We then describe the noise learning procedure, together with the two Markovian models against which we compare our results (Sec.~\ref{sm:sec:nm-fit}) and validate it on simulated data (Sec.~\ref{sm:sec:validation}). The learned model parameters corresponding to the data from the main text are shown in Sec.~\ref{sm:sec:nm-params}. We also discuss residual coupler excitation as a likely dominant microscopic origin of the non-Markovian edge terms (Sec.~\ref{sm:sec:excited_coupler}). We then describe the non-Markovian error cancellation procedure (Sec.~\ref{sm:sec:PEC_sampling}) and the cost and benefit of the edge-based post-selection (Sec.~\ref{sm:sec:post-selection}). Finally, we provide additional details on the held-out validation (Sec.~\ref{sm:sec:held-out_validation}), test the assumption that the fluctuators do not switch during a circuit (Sec.~\ref{sm:sec:switch}), and describe the drift of the SPAM factors (Sec.~\ref{sm:sec:spam-drift}).

\tableofcontents

\section{Non-Markovian noise model}
\label{sm:sec:nm-model}

\subsection{Model}
\label{sm:subsec:model}

We consider a circuit layout of $n$ qubits whose connectivity is described by a coupling graph $\mathcal G = (\mathcal V, \mathcal E)$, where the nodes $\mathcal V$ are the qubits and the edges $\mathcal E$ are the pairs of qubits on which the circuit applies CZ gates. A circuit alternates layers of single-qubit gates with CZ layers $\ell$, each of which applies CZ gates on a set $E_{\ell} \subseteq \mathcal E$ of disjoint edges. The circuit uses $L$ CZ gate layers, which we label by letters, such as $A$ and $B$, and every edge belongs to exactly one of them. In this work, the layout is a ring of $n = 12$ qubits, with $\lvert \mathcal E \rvert = 12$ edges and two CZ layers: $A$, on the edges $\{(0,1),(2,3),\dots\}$ and $B$, on $\{(1,2),(3,4),\dots,(11,0)\}$ (see Fig.~\ref{sm:fig:device_layout}), such that every qubit takes part in a CZ gate in both layers. After each layer $\ell$, a Markovian Pauli channel $\Lambda_\ell^M$, generated by a sparse local Pauli-Lindblad model, acts on all the qubits~\cite{van_den_berg_probabilistic_2023}. Its generators are the one- and two-local Pauli operators supported on the nodes and edges of $\mathcal G$, including the qubits and edges on which the layer applies no CZ gate. In addition, each qubit (node) and each edge carries an independent fluctuator that takes one of two values. Fluctuator $j$ is active with probability $p_j$, sampled once per circuit execution and held fixed throughout it. An active node fluctuator adds a single-qubit channel after every layer, while an active edge fluctuator adds a two-qubit channel only after the layer that applies the CZ gate of that edge.

This noise model can be viewed as arising from a shot-to-shot stochastic Lindbladian. Before each shot, the node and edge activation vectors $\mathbf{s_q} \in \{0,1 \}^{\lvert \mathcal V \rvert}$ and $\mathbf{s_e} \in \{0,1\}^{\lvert \mathcal E \rvert}$ are sampled according to their respective activation probabilities $p_j$. Then, for this whole shot, whenever layer $\ell$ is applied, Pauli-Lindblad noise corresponding to the generator:
\begin{equation}
    \mathcal L_{\ell\vert \mathbf{s_q}, \mathbf{s_e}} = \mathcal L_{\ell}^M + \sum_{q} s_q \mathcal L_q^N + \sum_{e \in E_{\ell}} s_e \mathcal L_{e}^E \label{sm:eq:lindbladian}
\end{equation}
is applied, where $E_{\ell}$ is the set of all edges subject to a CZ gate in $\ell$ and $\mathcal L_{q}^{N}$ ($\mathcal L_{e}^{E}$) is the generator associated with node $q$ (edge $e$). For a circuit with layer sequence $\boldsymbol{\ell} = (\ell_1, \dots, \ell_d)$, the noise following step $t$ is therefore generated by $\mathcal L_{\ell_t \vert \boldsymbol{s_q}, \boldsymbol{s_e}}$, with the same configuration $\boldsymbol{s_q}, \boldsymbol{s_e}$ at every step. For a fixed configuration, the noise is therefore Markovian: each application of a layer is followed by the same Pauli channel, independently of the other layers, and each shot can be simulated as such. We use the term Markovian in this sense only. 

The channel $\Lambda_j$ that an active fluctuator $j$ adds has the Pauli fidelities
\begin{equation}
    f_{j,b} \equiv \frac{1}{2^n} \mathrm{tr}(P_b \Lambda_j(P_b))  = \exp\left[ -2 \sum_g \lambda_{j,g} \langle P_g, P_b \rangle \right],
\end{equation}
which depend on their respective Pauli-Lindblad rates, $\lambda_{j,g}$ \cite{van_den_berg_probabilistic_2023}, where $\langle P_a, P_b \rangle$ denotes the symplectic inner product, which is equal to $1$ when $P_a$ and $P_b$ anti-commute and $0$ otherwise. A node has $3$ excess rates while an edge has $15$ excess rates, of which only $9$ are independent under the symmetry assumption of Sec.~\ref{sm:subsec:symmetry}. Similarly, the Markovian channel associated with layer $\ell$ has fidelities:
\begin{equation}
    f_{\ell,b}^M \equiv \frac{1}{2^n} \mathrm{tr}(P_b \Lambda_{\ell}^M(P_b))  = \exp\left[ -2 \sum_g \lambda_{\ell,g}^M \langle P_g, P_b \rangle \right],
\end{equation}
where the sum runs over the $3 \lvert \mathcal V \rvert + 9 \lvert \mathcal E \rvert$ one- and two-local Pauli generators supported on the nodes and edges of $\mathcal G$, i.e., over 144 generators for our ring.

It has been shown that even if some of the Pauli-Lindblad rates are negative, the resulting channel can still be a physical noise channel \cite{seif2026singlesnapshotnonmarkovianitypauli, kattemolleNonMarkovianityInducedPauli2026}. In this work, we therefore allow for the rates of our model to be negative but impose complete positivity on the channel associated with each fluctuator individually.

\subsection{Symmetry assumption}
\label{sm:subsec:symmetry}

In this work, we assume that the channels of the edge fluctuators are \textit{CZ symmetric} \cite{malekakhlagh2026symmetriespaulinoiselindbladian}, meaning that the Pauli fidelities associated with a Pauli observable $P_b$ and with its image under the CZ gate of the corresponding edge are equal. On the two qubits of an edge, the CZ gate exchanges the Paulis of the six pairs $\{XI, XZ \}$, $\{IX, ZX \}$, $\{YI, YZ \}$, $\{IY, ZY \}$, $\{XX, YY \}$, $\{XY,YX\}$ and leaves $IZ$, $ZI$ and $ZZ$ unchanged. We impose the symmetry through the parametrization of each edge fluctuator, by using the same excess rate for the two generators of each pair, which makes the fidelities of the two Paulis of each pair equal.

Because repeating a layer only gives access to the geometric mean of these two fidelities \cite{chenLearnabilityPauliNoise2023a}, this ensures that all the parameters of the edge fluctuators can be identified from our learning data. We adopt this symmetry as a physically motivated modeling assumption, supported -- but not guaranteed -- by the first-order Lindbladian analysis of Ref.~\cite{malekakhlagh2026symmetriespaulinoiselindbladian}. Within this assumption, there are $9$ independent fidelities $f_{e,b}^E$ per edge. We do not impose any symmetry on the node fluctuators, for which the number of fidelities $f_{q,b}^N$ remains $3$. 

The node fluctuators do not require such an assumption. For instance, the CZ gate maps $IY$ to $ZY$. The learning curve of $IY$ thus depends on the edge fluctuator only through the product of its fidelities for $IY$ and $ZY$, which is why we impose the symmetry. However, it only depends on the node fluctuators of its two qubits through a single fidelity each: the fidelity for $Y$ of the second qubit, whose Pauli does not change, and the fidelity for $Z$ of the first qubit, since the fidelity of $I$ is 1. More generally, the CZ gates never change the Pauli of a one-local observable on its qubit, and only add $Z$ operators on the neighboring qubits. The learning curves of the one-local observables therefore give access to each node fluctuator's fidelity separately. Together with the $\lvert \mathcal V \rvert + \lvert \mathcal E \rvert$ fluctuator probabilities, there are therefore $K = 4\lvert \mathcal V \rvert  + 10 \lvert \mathcal E \rvert$ fluctuator parameters, which we encode in the vector $\boldsymbol{\theta}$. This number grows linearly with the number of qubits for any connectivity in which each qubit has a bounded number of neighbors. For the ring of our experiment, $\lvert \mathcal E\rvert = n = 12$, such that $K = 14 n = 168$.

For the Markovian part of the noise, we only use this symmetry for the combinations of rates that our data do not determine. This part of the noise is described by $3 \lvert \mathcal V\rvert + 9 \lvert \mathcal E \rvert$ generators for each of the $L$ layers, i.e., by 144 generators for each layer of the ring, for a total of 288 Markovian rates. However, as mentioned above, these measurements do not give access to all of the rates \cite{van_den_berg_probabilistic_2023, chenLearnabilityPauliNoise2023a}. The cycle that repeats a single layer $\ell$ (Sec.~\ref{sm:subsec:cb}) only gives access to the sum of the two rates of each of the $6 \lvert E_{\ell} \rvert $ pairs of generators that are exchanged by the CZ gate of $\ell$. On the ring, the cycles $A$ and $B$ therefore only determine 108 independent combinations of the rates for each layer, since each layer has 36 such pairs. The alternating cycles give access to the differences between the rates of the two-qubit pairs $\{XX, YY\}$ and $\{ XY, YX \}$ of every edge $e$ such that each of its two qubits also takes part in a CZ gate of a layer other than that of $e$. On the ring, this is the case for every edge, such that $AB$ and $AABB$ give access to 24 additional combinations and the four cycles determine 240 of the 288 Markovian rates. We learn all these combinations from the data, without imposing symmetry on them. We fix the remaining combinations with the minimum-norm solution of the linear least-squares problem of Eq.~\eqref{sm:eq:chi_squared}. On the ring, there are 48 undetermined pairs, for which this choice is equivalent to the symmetry assumption made on the edge fluctuator rates. In summary, we make the symmetry assumption for all the parameters that the single-layer cycles do not determine, except for the combinations of Markovian rates that the alternating cycles determine, which we learn from the data.

\section{Experiment}
\label{sm:sec:experiment}

\subsection{Device and qubits}
\label{sm:subsec:device}
\begin{figure}
    \centering
    \includegraphics[width=1\linewidth]{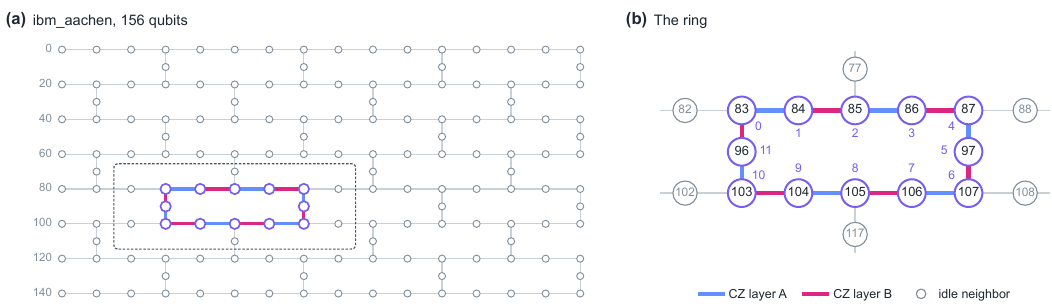}
    \caption{Layout of \texttt{ibm\_aachen} and the qubits we use. (a) The $156$ qubits and $176$ edges of the device, where the numbers on the left give the first qubit of each row. The qubits of our $12$-qubit ring are circled in purple, and its edges are colored by their CZ layer, $A$ (blue) or $B$ (magenta), as in Fig.~1(a) of the main text. The dashed box marks the region shown in (b). (b) The ring and the $6$ idle qubits that are coupled to it. The circles give the physical qubit numbers, and the purple numbers give the index of each qubit on the ring, which we use in the main text and in the rest of the SM.}
    \label{sm:fig:device_layout}
\end{figure}

All the experimental data presented in this work were collected on November $7$, $2026$, on \texttt{ibm\_aachen}, a $156$-qubit IBM Heron processor (revision $3$). We use a $12$-qubit ring formed of physical qubits $83$, $84$, $85$, $86$, $87$, $97$, $107$, $106$, $105$, $104$, $103$ and $96$, in ring order (see Fig.~\ref{sm:fig:device_layout}). The CZ layer \textit{A} acts on the pairs $(83,84)$, $(85,86)$, $(87,97)$, $(107,106)$, $(105,104)$ and $(103,96)$ and layer 
\textit{B} on qubit pairs $(84,85)$, $(86,87)$, $(97,107)$, $(106,105)$, $(104,103)$ and $(96,83)$. We chose this ring based on a short benchmark of the device performed earlier on the same day, in which it had the lowest SPAM errors of all the candidate rings and no qubit pair exhibited an anomalous two-qubit gate error. The calibration data reported by the device at the beginning of the experiment showed median $T_1$ and $T_2$ of 216~$\mu s$ and 262~$\mu s$, respectively. The median readout error is $0.52\%$, and the median CZ error is $0.11\%$. These numbers were used to establish the qubit ring as a good candidate for the experiment but were not used at any point after choosing this ring.

\subsection{Circuits}
\label{sm:subsec:circuits}

All circuits are implemented with Pauli twirling \cite{wallmanNoiseTailoringScalable2016b, PhysRevLett.76.722,knill2004faulttolerantpostselectedquantumcomputation, Kern_2005, Geller_2013}: each CZ layer is dressed with random single-qubit gates, which are merged with the single-qubit gates that interleave the CZ layers, such that the twirling does not add any physical layer. The measurements are twirled as well, by applying random $X$ gates before the measurement and flipping the corresponding outcomes classically~\cite{van_den_Berg_2022}. We generate the twirled circuits with the samplomatic package (version $0.21.0$, with Qiskit $2.4.2$) \cite{samplomatic, qiskit2024}, and compile them to the native gates of the device, $R_Z$, $\sqrt X$ and CZ. The only other gate is the slow $X$ gate of the post-check (Sec.~\ref{sm:subsec:flip_check}). We stress that Pauli twirling also tailors non-Markovian noise such as that of our model into Pauli noise \cite{brillant2026noisecorrelationsresourcepaulitwirled, winickConceptsConditionsError2022b, liu2026nonmarkoviannoisesuppressionsimplified}: since the noise of each fluctuator configuration is Markovian, the twirled noise of a circuit is a distribution of Pauli histories, i.e., of sequences of Pauli errors, one after each layer, which become correlated upon averaging over the random fluctuator states.

\begin{figure}
    \centering
    \includegraphics[width=0.5\linewidth]{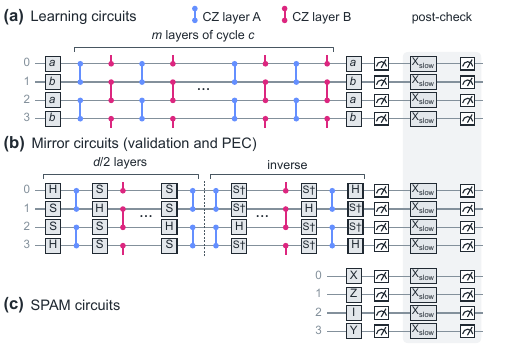}
    \caption{The three types of circuits of our experiment, illustrated on the qubits $0$ to $3$ of the ring. The CZ layers $A$ (blue) and $B$ (magenta) are colored as in Fig.~1(a) of the main text, and the short lines on qubits $0$ and $3$ are the CZ gates of layer $B$ on the pairs $(11,0)$ and $(3,4)$, which connect to the rest of the ring. Gray boxes are single-qubit gates. (a) The learning circuits prepare an eigenstate of the Pauli $a$ on the even qubits and of $b$ on the odd qubits, apply $m$ CZ layers following the cycle $c \in \{A, B, AB, AABB\}$ (here $AB$) and measure in the same bases. (b) The mirror circuits of depth $d$, which we use for the held-out validation and the PEC experiment, apply $d/2$ CZ layers, each preceded by $H$ or $S$ on every qubit, and then the inverse of these layers, such that the whole circuit implements the identity. The CZ layers alternate between $A$ and $B$, as shown here, or are drawn at random from $\{A, B\}$, and all the qubits are measured in the $Z$ basis. (c) The SPAM circuits apply a random Pauli gate to every qubit before the measurement. Every circuit ends with the post-check, in which we apply a slow $X$ gate ($X_{\text{slow}}$) to every qubit and measure again. All the CZ layers and measurements are Pauli twirled. The twirling gates, which are merged into the single-qubit gates, are not shown.}
    \label{sm:fig:circuit_types}
\end{figure}

We use three types of circuits, depicted in Fig.~\ref{sm:fig:circuit_types}, all of which implement the identity in the absence of noise. First, the learning circuits prepare a product of Pauli eigenstates, with the same Pauli basis $a$ on all the even qubits of the ring and $b$ on all the odd qubits, $(a,b) \in \{ X, Y, Z \}^2$. Then, $m$ CZ layers, following cycle $c$, are applied, and the qubits are measured in the same basis. Second, the mirror circuits described in Sec.~\ref{sm:sec:held-out_validation} are used both for the held-out validation and for the PEC experiment. Finally, the SPAM circuits only apply a random Pauli gate to every qubit, followed by the twirled measurement. Every circuit ends with the post-check described in Sec.~\ref{sm:subsec:flip_check}. To average over the slow drifts of the device, the learning, validation, and SPAM circuits are split into $8$ interleaved blocks, each containing a share of every measurement.

\subsection{Post-check and edge-based post-selection}
\label{sm:subsec:flip_check}

Every circuit ends with the post-check of Ref.~\cite{barron2026observableestimationabsenceclassical}: after the measurement, a slow $X$ gate is applied to every qubit, followed by a second measurement. The slow $X$ gate is a narrowband $\pi$ pulse that flips only qubits in the computational subspace. The post-check therefore detects leakage out of the computational subspace, which is a common source of non-Markovian errors in transmon qubits \cite{barron2026observableestimationabsenceclassical}. In the absence of errors, every qubit should flip between the two measurements. We say that a qubit failed to flip in a given shot when its two measurements are equal. A qubit can also fail the check because of readout errors or imperfect gate calibration \cite{barron2026observableestimationabsenceclassical}, so discarding every shot in which a qubit failed to flip would discard a large fraction of the shots of a many-qubit circuit. Instead, following Ref.~\cite{barron2026observableestimationabsenceclassical}, we discard a shot only if both qubits of at least one edge failed to flip, which we refer to as edge-based post-selection. This only detects the errors that are correlated between connected qubits, but keeps most of the shots: between $88\%$ and $94\%$ for the circuits of this work (see Sec.~\ref{sm:sec:post-selection}). We apply this post-selection to all the data used in this work, i.e., to the learning, SPAM characterization, validation, and PEC data, and for all three noise models used in this work.

\subsection{Execution and timeline}

The noise learning and validation circuits, 32,200 circuits and 3.26 million shots in total, were executed in a single batch of 32 jobs on November 7, 2026, between 19:23 and 19:42 UTC. This part of the experiment took an estimated 17 minutes of QPU time. After fitting the noise models, we executed the PEC experiment on this ring in a second batch, between 19:50 and 19:59 UTC. For each noise model, we first measured new SPAM factors, using 200 randomizations with 200 shots each. Then, for each of the three PEC circuits, the three models successively ran their PEC ensemble. In order to verify the noise drift, following each PEC ensemble, the same circuit was run without PEC with $100$ randomizations of $100$ shots each. The order of the models rotates from one circuit to the next. The number of PEC samples is chosen to obtain a statistical error of 0.03 on every observable, as described in the main text.

\section{Noise learning procedure}
\label{sm:sec:nm-fit}

\subsection{Learning circuits}
\label{sm:subsec:cb}

To learn all the noise parameters, we measure the decay of Pauli expectation values under the repeated application of the CZ layers, as in the usual methods for learning Pauli channels \cite{erhardCharacterizingLargescaleQuantum2019a, van_den_berg_probabilistic_2023, Flammia_2020, Harper_2020}, augmented with additional cycles. The single-layer cycle $\ell$ repeats the layer $\ell$ an even number $m$ of times with Pauli twirling \cite{wallmanNoiseTailoringScalable2016b}. We also use cycles that alternate between two layers: for every pair of distinct layers $\ell$ and $\ell'$, we use the cycles $\ell \ell'$ and $\ell \ell\ell'\ell'$, which correspond to the periodic layer sequences $\ell\ell'\ell\ell' \dots$ and $\ell \ell\ell'\ell'\ell \ell\ell'\ell' \dots$. Together with the $L$ single-layer cycles, this gives $L^2$ cycles. We label each cycle by the layers that it repeats and denote a generic cycle by $c$. In this work, our learning data therefore consists of four cycles $c \in \{ A, B, AB, AABB \}$. For a cycle $c$, we denote by $\ell_t$ the layer applied at step $t$ and by $m$ the total number of CZ layers. For example, the learning circuit of the cycle $AB$ at depth $m=4$ applies the layers $ABAB$. We also denote by $P_{b_t} = \ell_t \circ \cdots \circ \ell_1(P_b)$ the observable propagated through the first $t$ layers, where $\ell(P)$ denotes the conjugation of the Pauli operator $P$ by the CZ gates of layer $\ell$. The observable is propagated forward in time: it first goes through $\ell_1$ and last through $\ell_t$. Since a learning circuit prepares an eigenstate of $P_b$, the noise channel that follows step $t$ multiplies the signal by its fidelity for $P_{b_t}$. Because all CZ gates commute and square to the identity, $P_{b_t}$ comes back to $P_b$ after every $T_c$ layers, where the period $T_c$ is 2 for the single-layer cycles, such as $A$ and $B$, and 4 for the alternating cycles, such as $AB$ and $AABB$.  

\begin{figure}
    \centering
    \includegraphics[width=1\linewidth]{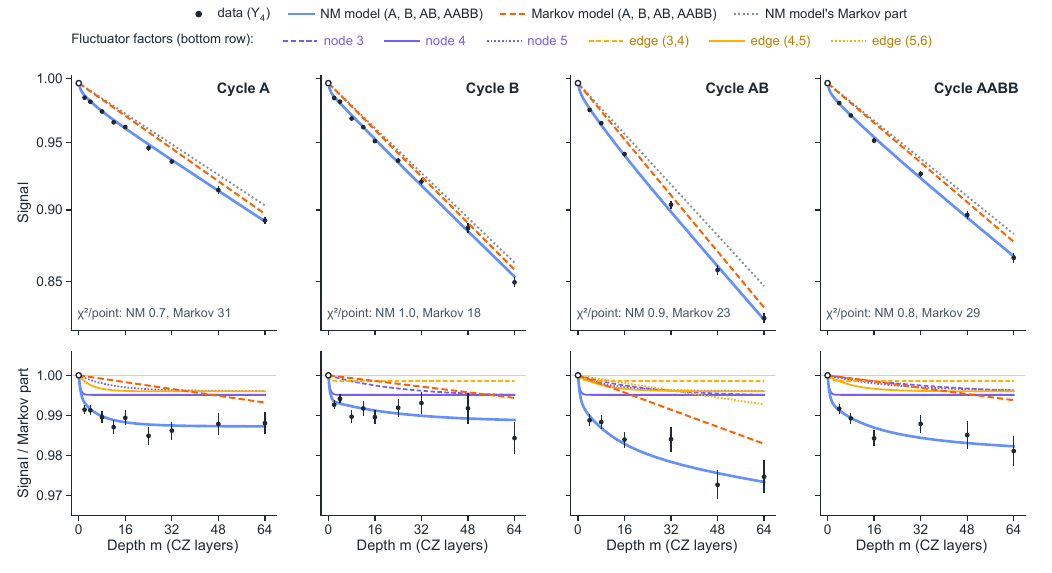}
    \caption{Learning curves of a single observable for the four cycles used in the fit. We show the decay of the $Y$ observable on qubit $4$, as in Fig.~1(c) of the main text, for the cycles $A$, $B$, $AB$, $AABB$ as a function of the number of CZ layers $m$. Top: measured data (black circles) compared with the non-Markovian model (solid blue line), the Markovian model fitted on the same four cycles (dashed orange line) and the Markovian contribution of the non-Markovian model (dotted gray line). The hollow circle at $m = 0$ is the measured SPAM factor. Both models start from that point, as they do when predicting any other circuit. The Markovian fit itself uses a free intercept for each curve (Sec.~\ref{sm:subsec:markov_baselines}): its straight line passes through the data at $m>0$, with a $\chi^2$ per point between $0.5$ and $1.3$, but its value at $m=0$ is about 1\% below the measured SPAM factor. Bottom: the same data and models divided by the Markovian contribution of the non-Markovian model, which isolates the effect of the fluctuators. Thin lines show the factor $1-p_j + p_j e^{-m \Gamma_j}$ of each fluctuator that affects that observable by more than $10^{-3}$ (purple for node fluctuators and gold for edge fluctuators). For every cycle, the data drops by about 1\% below the SPAM factor within the first one or two layers. This drop is explained by a fast node fluctuator on qubit 4 ($p = (0.49 \pm 0.04)\%$, from the spread of the fits of Sec.~\ref{sm:sec:validation}), which decays within a single layer, together with slower fluctuators on qubits 3 and 5 and on edges $(4,5)$ and $(5,6)$. The non-Markovian model reproduces all four curves from the SPAM factor, with a $\chi^2$ per point between 0.7 and 1.0, while the Markovian model started from the SPAM factor does not ($\chi^2$ between 18 and 31). Error bars are obtained from 200 bootstrap resamples of the learning data.}
    \label{sm:fig:sm_cb_anatomy}
\end{figure}

For a given fluctuator configuration $(\boldsymbol{s_e}, \boldsymbol{s_q})$, the noise is effectively Markovian such that the Pauli fidelity of $P_b$ for layer $\ell$ is simply:
\begin{equation}
    f_{\ell,b \vert \boldsymbol{s_q}, \boldsymbol{s_e}} = f_{\ell,b}^M \prod_{q} (f_{q,b}^N)^{s_q} \prod_{e \in E_{\ell}} (f_{e,b}^E)^{s_e}.
    \label{sm:eq:fid_layers}
\end{equation}
The decay curves predicted by our model can be obtained by averaging over the random fluctuator realizations:
\begin{equation}
    F_{c,b}(m) \equiv A_{b} \mathbb{E}_{\mathbf{s_{q}}, \mathbf{s_{e}}}\left[
    \prod_{t=1}^m f_{\ell_t, b_t \vert \boldsymbol{s_q}, \boldsymbol{s_e}}
    \right],
\end{equation}
where $A_{b}$ is a state preparation and measurement error factor which we assume to depend on the support of $P_b$ only. When $m$ is a multiple of $T_c$, which is the case for all the depths used in this work, the product over the $m$ steps only involves the fidelities averaged over one period:
\begin{equation}
    \overline{f}_{c,b}^M= \left( \prod_{t=1}^{T_c} f_{\ell_t, b_t}^M \right)^{1/T_c}, \quad \overline{f}_{c,q,b}^N= \left( \prod_{t=1}^{T_c} f_{q, b_t}^N \right)^{1/T_c}, \quad \overline{f}_{c,e,b}^E= \left( \prod_{\substack{t = 1 \\e \in E_{\ell_t} }}^{T_c} f_{e, b_t}^E \right)^{1/T_c}.
    \label{sm:eq:avg_fids}
\end{equation}
The bar denotes the geometric mean over one period of cycle $c$. This average depends on the layers of the cycle, which is why it carries the index $c$, while the fidelities of Eq.~\eqref{sm:eq:fid_layers} belong to a single layer. As in Eq.~\eqref{sm:eq:fid_layers}, the product for a node fluctuator runs over all the steps, while the product for an edge fluctuator only runs over the steps at which its CZ gate is applied. Since the fluctuators are independent, we can easily compute this average, which leads to the simple structure:
\begin{equation}
    F_{c,b}(m) = A_{b} (\overline{f}_{c,b}^M)^m \prod_{q}[1-p_q+p_q(\overline{f}_{c,q,b}^N)^m] \prod_{e}[1-p_e+p_e(\overline{f}_{c,e,b}^E)^m]\label{sm:eq:model_fidelity}.
\end{equation}
The decay therefore corresponds to a sum of exponentials. Furthermore, as $m$ increases, the factors corresponding to each fluctuator approach $1-p_q$ and $1-p_e$, while $\overline{f}_{c,q,b}^N$ and $\overline{f}_{c,e,b}^E$  set the timescales of the decay towards these values; see Fig.~\ref{sm:fig:sm_cb_anatomy}.

Our fitting procedure utilizes the learning data associated with the decay of every one- and two-local Pauli observable on the coupling graph, denoted by the set $\mathbb K_2$, which contains $3 \vert \mathcal V \rvert + 9\lvert \mathcal E \rvert $ observables. For our $12$-qubit ring, this set contains 144 observables, 36 single-qubit and 108 two-qubit observables, which we measure using 9 different Pauli measurement settings. As we will see next, it will be useful to have many data points at short depths in order to resolve the fluctuator fidelities, which have been observed to decay much faster than their Markovian counterpart. Furthermore, we also use data at large depths, which will be useful to obtain initial estimates for the fluctuator probabilities. Specifically, for the experiment presented in the main text, we measure cycles $A$ and $B$ with depths $m \in \{2,4,8,12,16,24,32,48,64 \}$ and the cycles $AB$ and $AABB$ with depths $m\in \{ 4,8,16,32,48,64 \}$, for a total of 4320 data points. Each data point is obtained from 100 randomizations with 100 shots each. The error bars of each data point are obtained from a bootstrap over the randomizations, with 200 resamples. All the learning data are post-selected, as described in Sec.~\ref{sm:subsec:flip_check}.

In addition to this, we measure SPAM errors by measuring the twirled expectation values at depth $0$, using 200 randomizations with 200 shots each. We repeat this measurement before the learning circuits, before held-out validation circuits, and before the PEC experiment of each noise model, such that each data set is normalized by its own SPAM factor. Several methods to mitigate SPAM errors exist \cite{van_den_Berg_2022, bravyi_mitigating_2021}. Since the purpose of this work is to establish the validity of our noise model and the usefulness of our error mitigation strategy, all the circuits that are executed are such that the total circuit would amount to the identity operator in the absence of noise. As such, twirled SPAM errors only affect observable expectation values through multiplicative factors. We make the assumption that these factors depend only on the support of the operator that is measured, as was done in Ref.~\cite{van_den_Berg_2022}. Hence, they can be efficiently characterized by looking at depth-$0$ preparation and measurement circuits. Because the effect of these errors is simply a scalar factor, we can mitigate them passively by dividing them out of the measurement expectation values, which is what we do here.

\subsection{Markovian baselines}
\label{sm:subsec:markov_baselines}

We compare our non-Markovian model with two Markovian models. Both are learned from the same post-selected learning data as our model (Sec.~\ref{sm:sec:post-selection}), and both use the same measured SPAM factors. Fig.~\ref{sm:fig:sm_cb_anatomy} compares the Markovian model fitted on the four cycles with the non-Markovian model on the learning curves of a single observable, while Figs.~ \ref{sm:fig:fitting_validation}, \ref{sm:fig:post-selection}, \ref{sm:fig:held-out_validation} and \ref{sm:fig:held-out_validation_depths} compare all three models on simulated data and on held-out circuits.

The first model corresponds to the usual procedure to learn sparse Pauli-Lindblad noise models \cite{van_den_Berg_2022, barron2026observableestimationabsenceclassical}, using only the single-layer cycles, i.e., cycles $A$ and $B$ on the ring. For each curve, we fit the log-fidelities at depths $m>0$ to a straight line, $\log \tilde F_k \approx \beta_0 - \gamma_{\ell,b} m_k$, with a free intercept $\beta_0$ which we then discard. Assuming that the Markovian fidelities are CZ symmetric, the slopes $\gamma_{\ell,b}$ of the cycle $\ell$ are then related to the Pauli-Lindblad rates of the layer $\ell$ through $\gamma_{\ell,b} = 2 \sum_{g} \lambda_{\ell,g}^M \langle P_g, P_b\rangle$. We solve the linear system of equations by least squares, without imposing sign constraints on the rates.

Although the first Markovian model is learned using the standard procedure, one might question if the non-Markovian model only has better performance than the Markovian one because it has access to more data. To establish a fair comparison, we also consider a second Markovian model, which is fitted on the same learning data as our non-Markovian model, i.e., on all the cycles, which on the ring are the four cycles $A$, $B$, $AB$ and $AABB$. We again fit straight lines with one free intercept per curve, which we discard. However, the slopes are now fitted jointly, as $2 (D \textbf{r})_k / T_c$, where $\textbf{r}$ is the vector of the Markovian rates of all the layers, i.e., of the 288 rates of the ring, which all the cycles share, and $D$ is the design matrix of the learning curves \cite{Chen_2026}. Its entry $D_{k, (\ell, g)}$ counts the steps $t$ of one period at which $\ell_t = \ell$ and the generator $P_g$ anti-commutes with the propagated observable $P_{b_t}$. The combinations of rates that our data do not determine (Sec.~\ref{sm:subsec:symmetry}) span the null space of $D$. We solve for these rates by weighted least squares.

For PEC, we use the standard inversion of the Pauli-Lindblad model, in which each generator is inverted independently \cite{van_den_berg_probabilistic_2023}. For the three depth-30 circuits of the PEC experiment, this leads to shot overheads of $\gamma^2 = 8.44$ and $\gamma^2 = 9.74$ for the Markovian models fitted on the cycles $A$ and $B$ and on the four cycles, respectively.

\subsection{Step-by-step learning protocol}
\label{sm:subsec:step-by-step_protocol}

In this section we describe the procedure that we use to learn the parameters of the non-Markovian model. We describe it for a general coupling graph with any number $L$ of CZ layers and give the choices that we made for the 12-qubit ring of our experiment, which are the ones that the general rules give on the ring. The procedure can be divided into four steps, which are outlined below. We then validate it on simulated data in Sec.~\ref{sm:sec:validation} and evaluate the learned model on held-out circuits in Sec.~\ref{sm:sec:held-out_validation}.

\begin{protocol*}{Fitting roadmap}
\begin{enumerate}
  \item \textbf{Define the objective.} Fit the log-signals and eliminate the linear Markovian slopes analytically
  \item \textbf{Initialize locally.} Estimate probabilities from curve tails and fit small groups of neighboring qubits from several starting points. See Fig.~\ref{sm:fig:growing_patch}(a).
  \item \textbf{Grow and join.} Extend the local fits and connect them until they cover the coupling graph. See Fig.~\ref{sm:fig:growing_patch}(a,b)
  \item \textbf{Refine the full model.} Refit overlapping groups, then reconstruct the Markovian rates. See Fig.~\ref{sm:fig:growing_patch}(c)
\end{enumerate}
\end{protocol*}

\subsubsection*{Step 1: Objective and physical constraints}

In this section, we define the objective function that our procedure minimizes in order to characterize the noise parameters. We denote the different measured data points by the tuples $k = (c, b, m_k)$ containing the cycle, the observable, and the depth. We denote the measured fidelities $\tilde F_k$ with a tilde to distinguish them from the model fidelities from Eq.~\eqref{sm:eq:model_fidelity}. It is useful to define the SPAM-corrected log-fidelities:
\begin{equation}
    y_k = \log(\tilde F_k) - \log(A_{b}).\label{sm:eq:spam_corrected_log_fid}
\end{equation}
The SPAM factor $A_{b}$ does not have a tilde in Eq.~\eqref{sm:eq:spam_corrected_log_fid} since these parameters are not fitted, but instead assumed exact from the depth-$0$ measurements. Our model's prediction of the SPAM corrected log-fidelities depends non-linearly on the fluctuator parameters $\boldsymbol{\theta}$ but only linearly on the Markovian rates of the $L$ layers, which we encode in the vector $\textbf{r}=(\boldsymbol{\lambda}_1^M, \dots,  \boldsymbol{\lambda}_L^M)$ of $L(3 \lvert \mathcal V \rvert + 9 \lvert \mathcal E \rvert)$ rates, i.e., $\textbf{r}=(\boldsymbol{\lambda}_A^M, \boldsymbol{\lambda}_B^M)$ with 288 rates for the ring. Using Eq.~\eqref{sm:eq:avg_fids} to define average log fidelities $\Gamma_{j,k} = -\log(\overline{f}_{c,j,b})$, the expression for our model's prediction, for a data tuple $k$, is given by:
\begin{equation}
    \mu_{k}(\boldsymbol{\theta}, \textbf{r}) = - \frac{2 m_k}{T_c} (D \textbf{r})_k + T_k (\boldsymbol{\theta}), \quad T_k(\boldsymbol{\theta}) = \sum_{j} \log [1-p_j + p_j e^{-m_k \Gamma_{j,k}}],
\end{equation}
where the sum runs over all the $\lvert \mathcal V \rvert + \lvert \mathcal E\rvert  $ fluctuators (24 for the ring). The design matrix $D$ is the one defined in Sec.~\ref{sm:subsec:markov_baselines}, such that the first term is the logarithm of the Markovian factor $(\overline f_{c,b}^M)^{m_k}$ of Eq.~\eqref{sm:eq:model_fidelity}.

We minimize the weighted residual sum
\begin{equation}
    \chi^2(\boldsymbol{\theta}) = \min_{\textbf{r}} \sum_{k = 1}^N \left[ \frac{\mu_k(\boldsymbol{\theta}, \textbf{r}) - y_k}{\sigma_k} \right]^2, \label{sm:eq:chi_squared}
\end{equation}
where $\sigma_k = \delta F_k/ \tilde F_k$ is the bootstrap error of the measured fidelity. Importantly, because $\mu_k(\boldsymbol{\theta}, \textbf{r})$ only depends linearly on the Markovian rates, the best parameters $\textbf{r}$ can be found analytically for any fixed $\boldsymbol{\theta}$ by solving a linear least squares problem. Eliminating them leaves a nonlinear search over the $K$ fluctuator parameters, 168 for the ring. All objective values below use this same elimination.

The fit requires complete positivity (CP) of every fluctuator channel.  For a fluctuator $j$ acting on $w$ qubits, its Pauli error probabilities are:
\begin{equation}
    q_j(P) = \frac{1}{4^w} \sum_Q (-1)^{\langle P,Q \rangle} f_j(Q) \geq 0.
\end{equation}
For better conditioning of the fit, we additionally impose $10^{-4} \leq p_j \leq 0.05$ and $\lvert \lambda_{j,g} \rvert \leq 0.8$. We allow negative excess rates, as long as the channel of each fluctuator remains CP. Our fitting procedure only accepts results satisfying $q_j(P) \geq -10^{-7}$ for every fluctuator. This small CP error is designed to avoid rejecting solutions that are close to being CP and for which the small negative probabilities do not have any physical consequences. We do not constrain the Markovian rates, which are obtained by linear least squares, as for the Markovian baselines.

Because our objective function Eq.~\eqref{sm:eq:chi_squared} is highly non-linear in the fluctuator parameters $\boldsymbol{\theta}$, the best way of minimizing it is not obvious a priori. In the next sections, we propose a scalable method to efficiently identify the parameters in $\boldsymbol \theta$ that minimize it.

\subsubsection*{Step 2: Initialize small local fits}

\begin{figure}
    \centering
    \includegraphics[width=1\linewidth]{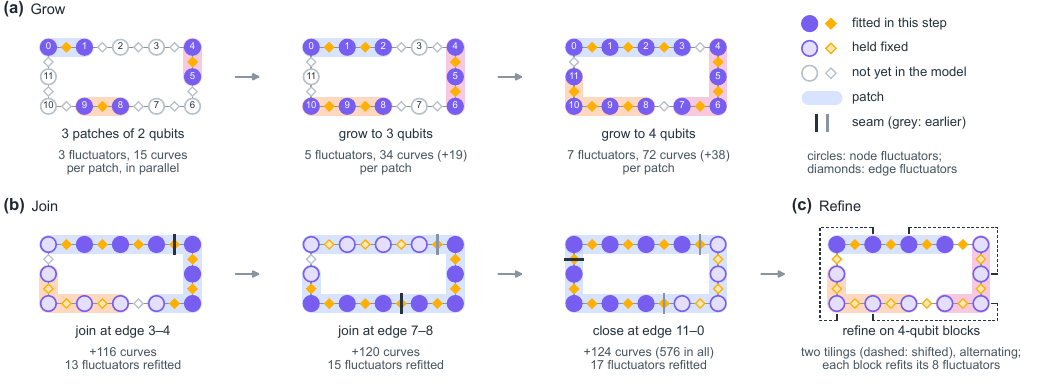}
    \caption{Growing patch procedure used to fit the non-Markovian model on the 12-qubit ring, using the learning data of the four cycles $A$, $B$, $AB$ and $AABB$. Filled symbols correspond to fluctuators that are optimized at a given step, light symbols to fluctuators that are held fixed, and empty gray symbols to fluctuators that are not yet part of the model. (a) Three patches are grown in parallel. Each starts from a 2-qubit window, with 3 fluctuators and 15 learning curves, and is extended one qubit at a time by adding a node and an edge fluctuator. A learning curve is only included in the fit once all the fluctuators it depends on are in the window. (b) The patches are then joined at their intersection seam (3-4), then (7-8), and finally closed at (11-0). At each of these steps, all the curves that depend only on fluctuators present in the window are added, and the fluctuators they depend on are refitted. The only exceptions are the curves that cross the last seam, which are only added when the ring is closed. (c) The full model is finally refined on 4-qubit blocks, alternating between two tilings shifted by two qubits (shaded bands and dashed boxes). Each block refits its 8 fluctuators, using every learning curve. The two tilings alternate until no block lowers $\chi^2$ by more than $0.01 \chi^2/\nu$, with at most 16 sweeps. At each step, we try 5 initial regimes for every new fluctuator, use additional regimes when the fit fails, and keep up to 3 candidate solutions.}
    \label{sm:fig:growing_patch}
\end{figure}

To minimize $\chi^2(\boldsymbol{\theta})$ in a way that is scalable with system size, we propose to minimize the cost function on disjoint patches of qubits, as depicted in Fig.~\ref{sm:fig:growing_patch}. Each patch is a connected group of a few qubits. On a coupling graph of $n$ qubits, we use $\lfloor n/4 \rfloor$ patches, with sizes as equal as possible, which we build one after the other. We make this choice because it has worked well in the examples that we have tested. In this work, we use three patches of $4$ qubits each on the ring. They are optimized independently and in parallel, before being joined together (see step 3) and refined (see step 4). This method is heuristically motivated by the locality of the learning curves: the curve of a one- or two-local observable only depends on the node fluctuators of its qubits and of their neighbors, and on the edge fluctuators that touch these qubits, since the CZ gates only spread the observable onto neighboring qubits. The parameters of two patches are therefore only coupled through the curves near the seam between them, which we add when joining the patches (Step 3).

To initialize each patch, we pick a window of its first two qubits, which are neighbors, and optimize only the parameters of the two corresponding node fluctuators and of the edge fluctuator between them. To do so, we only use the learning curves that are unaffected by parameters associated with other fluctuators, which we refer to as interior curves. As in Step 1, the Markovian part of these curves is eliminated by linear least squares for every value of these parameters. For the first window of each patch on the ring, there are 15 such curves.

\begin{table}[t]
    \centering
    \caption{
        Initial parameter choices for the local fits. The estimate $p_j^{\text{tail}}$ is obtained from the tails of the learning curves. Each listed rate is assigned to
        every independent excess-rate component of the corresponding fluctuator initialization. All parameters subsequently vary during optimization.
    }
    \label{tab:initial_parameters}
    \small
    \setlength{\tabcolsep}{4pt}
    \begin{tabular}{lccc}
        \hline\hline
        Regime & Initial $p_j$ & Each node rate & Each edge rate \\
        \hline
        Fast
            & $p_j^{\text{tail}}$ & $0.4$ & $0.1$ \\
        Intermediate
            & $0.01$ & $0.025$ & $0.006$ \\
        Slow
            & $0.06$ & $8\times10^{-4}$ & $2\times10^{-4}$ \\
        Weak
            & $3\times10^{-4}$ & $0.02$ & $0.005$ \\
        Weak--slow
            & $3\times10^{-4}$ & $8\times10^{-4}$ & $2\times10^{-4}$ \\
        \hline\hline
    \end{tabular}
    \label{sm:table:fluctuator_families}
\end{table}

Because $\chi^2(\boldsymbol{\theta})$ has local minima, we use different initial parameters spanning different fluctuator regimes. For each fluctuator, we identify five parameter families that capture all fluctuators observed in experiments and list their initial values in Table~\ref{sm:table:fluctuator_families}.

For the first category (fast), decay rates are large such that the effect of the fluctuator on the log-fidelities for depths larger than $\approx10$ is simply to add a term $\log(1-p_j)$. The log-fidelities therefore decay linearly, with a slope corresponding to the Markovian decay rate and an intercept of $\sum_j \log(1-p_j)$. Fitting the tails therefore provides an initial estimate $p_j^{\text{tail}}$. For other fluctuators which would correspond to slower decay, this approximation is not valid and we pick different initial probabilities as outlined in Table~\ref{sm:table:fluctuator_families}.

Since each initial window has three fluctuators and we try each of the five regimes in Table~\ref{sm:table:fluctuator_families} for each, there are $5^3 = 125$ combinations of initial parameters. Each starting point is optimized briefly, with at most 300 function evaluations, using bounded non-linear least squares. We then optimize the six solutions with the lowest $\chi^2$ further with the same solver. We next select the two best distinct solutions and refine them further using Gauss-Newton iterations. If the resulting channels are CP, further bounded fits use tighter tolerances. Otherwise, we use sequential least squares programming (SLSQP) \cite{kraft1988slsqp}, with explicit constraints requiring all probabilities to be nonnegative. Both cases include additional Gauss-Newton refinement. Each fit stops when it reaches a relative tolerance of $10^{-8}$ or after a maximum number of iterations, so no decision in the procedure relies on an absolute value of $\chi^2$. Among the refined solutions, we retain those that are CP and satisfy the parameter bounds. 

If no solution passes this test, the procedure falls back to additional starting points and, if needed, regrows the patch from its other end. In our experiment, every step passed the test on the first attempt, so we never used these fallbacks.

\subsubsection*{Step 3: Grow and join the local fits}

Once the initial windows are optimized, we grow them by adding qubits one at a time. On the 12-qubit ring analyzed in this work, three independent fits are done for qubits 0-3, 4-7 and 8-11 (Fig.~\ref{sm:fig:growing_patch}). Each patch starts with two qubits and grows one qubit at a time, adding its node fluctuator and the fluctuators of all the edges that connect it to the patch (a single edge on the ring, and more when the new qubit closes a loop of the coupling graph), together with the learning curves whose fluctuators now all lie in the window. Each retained solution from the previous step tries all $5^k$ starting combinations of the $k$ new fluctuators, i.e., $5^2$ on the ring, drawn from the categories of Table~\ref{sm:table:fluctuator_families}. At each step, we vary the new fluctuators together with the previously fitted fluctuators on which the newly added learning curves depend, while holding all other parameters fixed. Varying these fluctuators, however, also affects curves fitted in earlier steps, which can depend on fluctuators that are held fixed. For instance, when the patches $0$-$3$ and $4$-$7$ are joined through the edge $(3,4)$, the new curves depend on the node fluctuators of qubits $1$ to $6$ and on the edge fluctuators between them, but the curves of qubits $1$ and $6$ also depend on the node fluctuators of qubits $0$ and $7$. We therefore also vary these fluctuators when refining the two best solutions, as in Step~2. On coupling graphs with higher connectivity than the ring, the number of fitted fluctuators can become large. The cost of each step can then be kept bounded by capping the number of fluctuators that are varied, keeping those closest to the new ones on the coupling graph and holding the others fixed. Fluctuators held fixed in this way are varied again in later steps and in the refinement of the full model (Step~4). On our $12$-qubit ring, the number of fluctuators varied in a step is small, and no such cap is needed. At each step, up to three solutions are retained, and each is used to grow the patch further.

Among starting points, physically valid solutions are ranked by $\chi^2$. We reject extensions whose increase in $\chi^2$ per added degree of freedom exceeds ten times the smallest $\chi^2$ per degree of freedom in preceding local fits. Degrees of freedom are counted as the number of data points used for the local fits minus the number of Markovian rates that are fitted and the number of fluctuator parameters that are fitted. This is a coarse filter for failed extensions.

The patches are then joined pairwise through the edges that connect them, which we call seams, until a single patch covers the coupling graph. When two patches are connected by several edges, we join them through one of these edges and then add the others one at a time, which closes the loops created by the join. On the ring, the seams are the edges $(3,4)$, $(7,8)$ and $(11,0)$: we first join qubits $0$-$3$ and $4$-$7$ through $(3,4)$, then join the result with qubits $8$-$11$ through $(7,8)$, and finally add $(11,0)$, which closes the ring (Fig.~\ref{sm:fig:growing_patch}(b)). For each seam, we add the learning curves that cross it, i.e., whose fluctuators now all lie in the merged patch. We optimize the new edge fluctuator, initialized from the same categories, together with all other fluctuators on which these curves depend. At each step, we leave out the curves that depend on qubits that are farther away on the patch than on the coupling graph. On the ring, these are the 9 curves that cross the last seam, which are only added when the ring is closed. The fit of our experiment used a version of this step in which all 24 fluctuators were refitted with the last seam. Refitting our data with the procedure described above gives the same model: $\chi^2$ changes by 0.013 and the predictions for held-out circuits change by less than 1\% of their statistical error.

\subsubsection*{Step 4: Refine the full model and recover Markovian rates}

The assembled model is refined by refitting groups of neighboring qubits in two partitions of the coupling graph that are shifted with respect to each other. On the ring, we use blocks of four qubits and two partitions shifted by two qubits, 0-3, 4-7, 8-11 and 2-5, 6-9, 10-1 (see Fig.~\ref{sm:fig:growing_patch}(c)). Each local refit varies the node fluctuators of the block and the edge fluctuators starting on its qubits, with all other fluctuator parameters held fixed. Each local refit minimizes the full objective of Eq.~\eqref{sm:eq:chi_squared} over these parameters. Only updates that keep every fluctuator channel CP and within the bounds of Step 1, and that lower $\chi^2$, are accepted.

Repeated passes stop when no local refit lowers the objective by more than $0.01\chi^2/\nu$, subject to a cap of $16$ passes, where $\nu$ is the number of degrees of freedom of the full fit, $\nu = 3912$ for the ring. Every retained solution is refined, and the one with the lowest valid objective is returned. This stopping condition establishes the stability of the local updates, but it does not guarantee a global minimum.

\section{Validation of the learning procedure}
\label{sm:sec:validation}

To test our fitting procedure, we apply it to simulated learning data generated from a known noise model. As the true noise model, we pick the non-Markovian model with the parameters learned in the experiment. We also pick the SPAM factors obtained from the experiment. We then simulate the learning data of the experiment, with the same cycles, observables and depths, giving:
\begin{equation}
    \log \tilde F_k = \log F_k^{\text{true}} + \eta \sigma_k z_k,
\end{equation}
where $F_k^{\text{true}}$ is the expectation value predicted by the true noise model, Eq. \eqref{sm:eq:model_fidelity}, $\sigma_k$ is the experimental error bar of the data point in $\log$ space, and $z_k$ is a standard normal random variable. The parameter $\eta$ allows us to set the noise strength relative to the experiment, with $\eta = 1$ corresponding to the noise of our experiment and $\eta = 0$ to exact data. We vary $\eta \in\{ 0.01, 0.1, 1\}$, and also consider exact data, in order to study the effect of shot noise on our procedure and its limitations.

We draw 10 noise realizations $z_k$, and use the same values for each $\eta$. We fit each generated data set as in the experiment, with the non-Markovian model, using either the learning data of the cycles $A$ and $B$ only or the data of all four cycles. To separate the limitations of the data from those of the optimization, we also refit each noisy data set starting from the true parameters, using the final refinement step of our procedure only. Finally, we fit the two Markovian models of Sec.~\ref{sm:subsec:markov_baselines} to the same data. We evaluate every fitted model on the 48 held-out validation circuits of the experiment (see Sec.~\ref{sm:sec:held-out_validation}), by comparing its predictions with those of the true model, without SPAM errors. For each circuit, we use a fixed set of 56 $Z$ observables, with five observables of each weight between $1$ and $11$ and the weight-12 observable. As a figure of merit, we use the median of $\lvert \log(\text{model}/\text{truth}) \rvert$.

\begin{figure}
    \centering
    \includegraphics[width=1\linewidth]{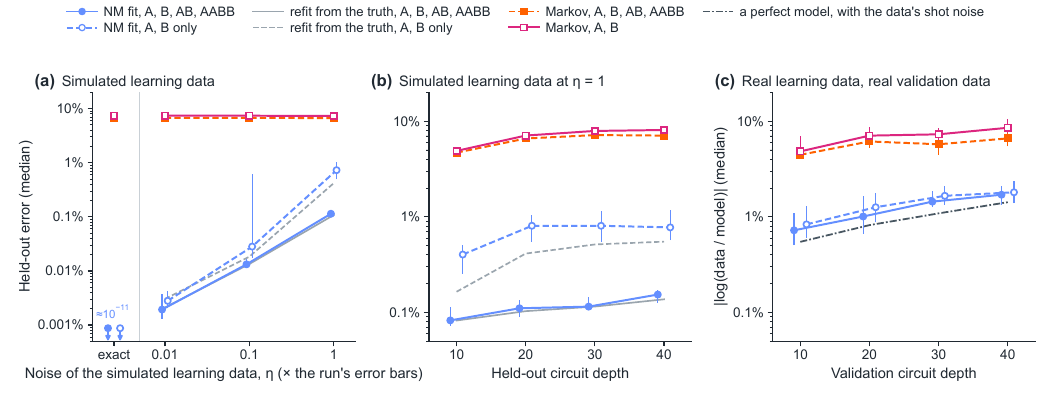}
    \caption{Validation of the fitting procedure on synthetic data. We compare a fit using only cycles $A$ and $B$ (hollow markers) with a fit that additionally uses cycles $AB$ and $AABB$ (plain markers). (a,b) We simulate training data from the non-Markovian model learned in the experiment, using the cycles and depths of the experiment, and add Gaussian noise with a standard deviation equal to $\eta$ times the experimental error bars. For each value of $\eta$, we generate 10 noise realizations. We fit the non-Markovian model exactly as in the experiment (circles). We also fit the same data starting from the true parameter values (gray lines), showing what the data allows. Finally, we fit the Markovian models (squares) for comparison. Each fit is evaluated on the 48 held-out validation circuits of the experiment, with 56 $Z$ observables each, using the median of $\vert \log(\text{model}/\text{truth})\vert$. (a) Median error as a function of $\eta$. Error bars show the 16-84\% range over noise realizations. For exact data, the errors of both non-Markovian fits are off scale (arrows), showing that our fitting procedure converges to great precision in that case. (b) Median error as a function of circuit depth for $\eta = 1$. (c) The same fits on the real learning data, evaluated on the real validation data. The error bars show the 16-84\% range over the 12 circuits of each depth and the dash-dotted line is the error that a perfect model would have, given the shot noise of the data.}
    \label{sm:fig:fitting_validation}
\end{figure}

The results are depicted in Fig.~\ref{sm:fig:fitting_validation}. For exact data $(\eta = 0)$, both non-Markovian fits recover each of the 168 fluctuator parameters of the true model to within an absolute error of $6\times 10^{-9}$, and predict held-out circuits with a median error of about $10^{-11}$. This confirms that our procedure is valid in the absence of noise.

For data at the noise level of the experiment $(\eta=1)$, both non-Markovian fits lead to held-out errors that are much lower than the ones of the Markovian fits. Furthermore, we see that adding cycles $AB$ and $AABB$ reduces the held-out errors by about an order of magnitude. This is not only due to the optimization. Indeed, this difference is present even when the optimization starts at the true noise model. With cycles $A$ and $B$ only, the data allow nearly degenerate wrong solutions. As the noise level $\eta$ diminishes, the two approaches become essentially equivalent. This means that, with a large shot budget, the $AB$ and $AABB$ cycles could be removed from the procedure.

Finally, in Fig.~\ref{sm:fig:fitting_validation}(c) we see that for the data from the actual experiment, cycles $A$ and $B$ alone might have sufficed, as both non-Markovian fitting approaches predict held-out observables with errors very close to shot noise. However, in other experiments not presented in the current paper, we have observed that adding these extra cycles led to substantial improvements, which is why we included them here.

\section{Learned noise model parameters}
\label{sm:sec:nm-params}

\begin{figure}
    \centering
    \includegraphics[width=1\linewidth]{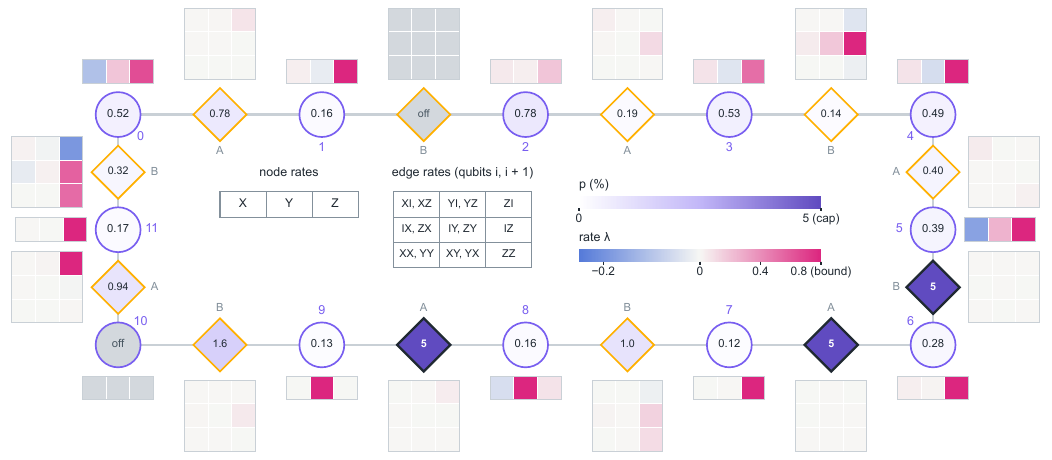}
    \caption{Parameters of the non-Markovian noise model learned in the experiment with edge-based post-selection. This is the model used for PEC, and it fits the learning data with $\chi^2/\nu = 1.32$. The circles and diamonds give the activation probabilities $p$, in percent, of the node fluctuator of each qubit and the edge fluctuator of each pair, whose CZ layer is indicated inside the ring. Black outlines mark the probabilities at the upper bound of $5\%$ imposed in the fit, and the gray fluctuators marked ``off'' are at the lower bound $10^{-4}$, for which the rates are not determined. Outside the ring, the colored cells next to each fluctuator give its excess rates per layer: on $X$, $Y$ and $Z$ for a node fluctuator and, for the edge fluctuator of the pair $(i,i+1)$, one rate for each Pauli that commutes with the CZ gate and one rate shared by each Pauli $P$ and its image $\mathrm{CZ}\, P\,\mathrm{CZ}$, arranged as in the key, where the first letter of each Pauli acts on qubit $i$. The fit bounds the rates at $0.8$. The purple numbers are the indices of the qubits on the ring.}
    \label{sm:fig:params_nm}
\end{figure}

Fig.~\ref{sm:fig:params_nm} shows the parameters of the non-Markovian noise model learned in the experiment with edge-based post-selection (Sec.~\ref{sm:subsec:flip_check}). This is the model used for PEC, and it fits the learning data with $\chi^2/\nu = 1.32$. Most fluctuators have activation probabilities around or below 1\%. The three exceptions are the edge fluctuators between qubits 5-6, 6-7, and 8-9, which are at the upper bound of 5\% imposed in the fit. These fluctuators have very low rates, and their effect on the learning curves is similar to that of low Markovian rates, such that only the product $p \lambda$ is constrained by the data.

Many node fluctuators have a large $Z$ rate, which produces the fast initial drop of the learning curves (see Fig.~\ref{sm:fig:sm_cb_anatomy}). 

\section{Noise induced by excited couplers}
\label{sm:sec:excited_coupler}

We believe that residual coupler excitation is a dominant microscopic origin of the non-Markovian edge terms learned in this work. Several edge fluctuators in Fig.~S6 have sizable excess Pauli-Lindblad rates in the $ZI$, $IZ$, and $ZZ$ sectors. An excited coupler dresses the energies of the two connected qubits, affecting their individual transition frequencies and their conditional interaction. When detuned from resonances that lead to population transfer, these energy shifts are the leading response, giving an approximately diagonal evolution within the computational subspace. For an edge $e=(i,i+1)$, we describe the occupation-induced contribution relative to the ground-state calibration by
\begin{equation}
 V_e(s_e)=\exp\!\left[-\frac{i s_e}{2}
 \sum_{g\in\{ZI,IZ,ZZ\}}\phi_{e,g}P_g\right],
 \qquad s_e\in\{0,1\}.
 \label{sm:eq:excited_coupler_phase}
\end{equation}
Here $s_e=0$ denotes a ground-state coupler and $s_e=1$ an excited one. The angles $\phi_{e,g}$ refer to one application of the layer containing $e$, and the terms in the Pauli string, from left to right, apply to qubits i and i+1, respectively. The $ZI$ and $IZ$ terms describe frequency-induced phases, whereas $ZZ$ describes a change of the two-qubit conditional phase. Pauli twirling yields an error channel with $II$, $ZI$, $IZ$, and $ZZ$ support. These operators commute with CZ, making this mechanism compatible with the CZ symmetry of Sec.~\ref{sm:subsec:symmetry}.

When the excitation lasts for the duration of a circuit execution, the same $s_e$ affects the edge’s gate in all applications of the layer. The twirls sample independent Pauli errors conditional on $s_e$, but averaging over its unobserved value correlates their histories. With activation probability $p_e$, this average supplies the factor $1-p_e+p_e(\bar f^E_{c,e,b})^m$ in Eq.~(\ref{sm:eq:model_fidelity}), with the cycle-averaged fidelity defined in Eq.~(\ref{sm:eq:avg_fids}). It therefore explains how a rare excited coupler can produce a rapid initial loss followed by a slower decay. We note that switching of the coupler occupation during a circuit relaxes this quasistatic approximation, as discussed in Sec.~\ref{sm:sec:switch}.

In terms of detection, the resulting coupler-induced detuning can in principle prevent the qubits from responding to the narrowband $X_{\mathrm{slow}}$ pulse of Sec.~\ref{sm:subsec:flip_check}, following Ref.~\cite{barron2026observableestimationabsenceclassical}, even without qubit leakage. Edge-based post-selection can remove such shots, while phase errors may survive when the detuning is small or the excitation decays before the check. Thus, the $Z$-type rates in Fig.~\ref{sm:fig:params_nm} are consistent with excited-coupler noise, although the fitted $p_e$ are effective parameters of the post-selected ensemble and do not uniquely determine coupler populations. Excitation exchange with neighboring couplers and possible weaker transitions in the three-excitation sector supply further mechanisms beyond this diagonal approximation.

\section{Details of the PEC sampling}
\label{sm:sec:PEC_sampling}

\subsection{Sampling and weights}

In this section, we give more details on the PEC procedure described in the End Matter of the main text, and we show that our importance weights reduce its overhead. We first recall the procedure. For a circuit with layer sequence $\boldsymbol \ell = (\ell_1, \dots \ell_d)$, the twirled noise of each shot is a random Pauli history $\mathbf P = (P_1, \dots P_d)$, where $P_t$ is the $n$-qubit Pauli error that follows step $t$, drawn from a distribution $Q_{\boldsymbol{\ell}}$. PEC inserts a Pauli correction $C_t$ after each step, such that the shot is subject to the history $\mathbf C \mathbf P = (C_1 P_1, \dots, C_d P_d)$, up to phases. We sample $\mathbf C$ from $\lvert \eta_{\boldsymbol{\ell}} \rvert/\gamma$, where $\eta_{\boldsymbol{\ell}}$ is the inverse of $Q_{\boldsymbol{\ell}}$ under convolution, $\sum_{\mathbf{C}} Q_{\boldsymbol{\ell}} (\mathbf C \mathbf P)\eta_{\boldsymbol{\ell}}(\mathbf C) = \delta_{\mathbf P, \mathbf I}$ with $\mathbf I$ the identity history, and $\gamma = \sum_{\mathbf C} \lvert \eta_{\boldsymbol{\ell}}(\mathbf C) \rvert$. Multiplying each measurement outcome by $\gamma \, \mathrm{sign}[\eta_{\boldsymbol{\ell}}(\mathbf C)]$ then gives an unbiased estimate of the noiseless expectation values, at the cost of a shot overhead $\gamma^2$ \cite{van_den_berg_probabilistic_2023,temme_error_2017}. Because the different noise sources are independent, the history of a shot is the product of independent histories, one for the Markovian noise and one for each fluctuator. The distribution $Q_{\boldsymbol{\ell}}$ is therefore the convolution of their history distributions, and its inverse $\eta_{\boldsymbol{\ell}}$ is the convolution of their inverses: we sample one correction history for each noise source and multiply them step by step. We invert the Markovian part as in Ref.~\cite{van_den_berg_probabilistic_2023}, independently for each layer and each generator. We therefore focus on a single fluctuator $s$, with activation probability $p_s$. Let $T_s$ be the set of steps at which it acts, i.e., all the steps for a node fluctuator and the steps whose layer applies its CZ gate for an edge fluctuator. A history of the fluctuator, $\textbf{g} = (g_t)_{t\in T_s}$, assigns a Pauli operator $g_t$ on the qubits of the fluctuator to each of these steps. Its distribution of Pauli histories can be written as
\begin{equation}
    Q_s = (1-p_s) \delta_{\textbf I} + p_s E_s,
\end{equation}
where $\delta_{\textbf I}$ is the distribution concentrated on the identity history and $E_s(\mathbf g)$ is the probability that the fluctuator applies the history $\mathbf g$ when it is active. When it is active, the fluctuator applies an independent Pauli error, drawn from the Pauli error distribution $q_s$ of its channel (see Step 1 of Sec.~\ref{sm:subsec:step-by-step_protocol}), after each of the steps $t\in T_s$: for a fixed configuration of the fluctuators, the noise is Markovian (Sec.~\ref{sm:sec:nm-model}). Therefore, $E_s(\mathbf g) = \prod_{t\in T_s} q_s(g_t)$. Defining $r_s = p_s/ (1-p_s)$, the inverse distribution is given by the Neumann series
\begin{equation}
    \eta_s = \frac{1}{1-p_s} \sum_{j=0}^{\infty} (-r_s)^j E_s^{j},
\end{equation}
where $E_s^{j}$ is the $j$-fold convolution of $E_s$, i.e., the distribution of the product of $j$ independent histories drawn from $E_s$, with $E_s^0 = \delta_{\mathbf I}$. This series converges whenever $p_s < 1/2$. The sampling procedure of the End Matter draws the correction history of the fluctuator without evaluating this series, in three steps. First, it draws $j \geq 0$ from the geometric distribution $\pi_s(j) = (1-r_s) r_s^j$. Second, it draws a history $\mathbf g$ from $E_s^j$, by drawing, for every step $t\in T_s$, a Pauli from $q_s^{(j)}$, the $j$-fold convolution of $q_s$. Third, it inserts $\mathbf g$ as the correction of this fluctuator and multiplies the measurement outcome by $\gamma_{N,s}(-1)^j$, with $\gamma_{N,s}= 1/(1-2 p_s)$. Since $\gamma_{N,s}(1-r_s) = 1/(1-p_s)$, the average weight associated with a given history $\textbf g$ is
\begin{equation}
    \sum_{j=0}^{\infty} \pi_s(j) E^j_s (\textbf g) \gamma_{N,s} (-1)^j = \eta_s(\textbf g).
\end{equation}
The procedure therefore implements the inverse of the fluctuator noise on average. Since every sample has a weight of magnitude $\gamma_{N,s}$, the contribution of the fluctuator to the shot overhead is $\gamma_{N,s}^2 = 1/(1-2p_s)^2$, independently of its rates. For the second decomposition of the End Matter, which conditions on the occurrence of an error, $p_s$ is replaced by $p'_s = p_s [1-E_s(\mathbf I)]$, the probability that the fluctuator inserts at least one error, such that its contribution to the shot overhead becomes $1/(1-2p'_s)^2$. In our experiment, we use the first decomposition $p = p_s$ and $E = E_s$, together with the importance weights below.

The importance weights that we propose in the End Matter replace the weight $\gamma_{N,s}(-1)^j$ by its conditional average given the sampled history,
\begin{equation}
    w_s(\textbf{g}) = \frac{\eta_s(\textbf{g})}{R_s(\textbf{g})} = \gamma_{N,s} \frac{\sum_j (-1)^j \pi_s(j) E^j_s(\textbf{g})}{\sum_j \pi_s(j) E^j_s(\textbf{g})} = \gamma_{N,s} \frac{S_{\text{even}} - S_{\text{odd}}}{S_{\text{even}} + S_{\text{odd}}}, \label{sm:eq:weight}
\end{equation}
where $R_s(\textbf g) = \sum_j \pi_s(j) E^j_s(\textbf g)$ is the probability of sampling the history $\textbf g$, and $S_{\text{even}}$ and $S_\text{odd}$ are the sums over the even and odd orders. This weight is simple to compute. Since the steps of a history drawn from $E_s^j$ are independent, $E_s^j(\mathbf g) = \prod_{t \in T_s}q_s^{(j)}(g_t) = \prod_{P}[q_s^{(j)}(P)]^{n_P(\mathbf g)}$, where $n_P(\mathbf g)$ is the number of steps at which $\mathbf g$ applies the Pauli P. Each weight therefore only requires the 4 or 16 counts $n_P(\mathbf g)$ of the sampled history, for a node or an edge fluctuator. Since $E_s^j(\mathbf g) \leq 1$, the terms of order $j$ and higher sum to at most $r_s^j$, and we stop the sums once this bound is below $10^{-15}$ times their partial sum. The total weight of a sample is then $W = \gamma_M \sigma_M \prod_s w_s$, where $\gamma_M$ and $\sigma_M$ are the overhead and the sign of the Markovian part.

\subsection{Unbiasedness and overhead bounds}

This procedure remains unbiased. For any function $f$ of the history, we have
\begin{equation}
    \mathbb E_{R_s}[w_s f] = \sum_{\textbf g} R_s(\textbf g) \frac{\eta_s(\textbf g)}{R_s(\textbf g)} f(\textbf g) = \sum_{\textbf g} \eta_s(\textbf g) f(\textbf g),
\end{equation}
which is the same average as with the original weights. The overhead of the procedure, given by $\mathbb E[w_s^2]$, is never larger than the original one $\gamma_{N,s}^2$. 

To see this, we first note from Eq.~\eqref{sm:eq:weight} that
\begin{equation}
    \lvert w_s(\textbf g) \rvert \leq \gamma_{N,s},
\end{equation}
for every history $\mathbf g$, from which it directly follows that:
\begin{equation}
    \mathbb E[w_s(\textbf g)^2] \leq \gamma_{N,s}^2. 
\end{equation}

\section{Cost and benefit of edge-based post-selection}
\label{sm:sec:post-selection}

\begin{figure}
    \centering
    \includegraphics[width=1\linewidth]{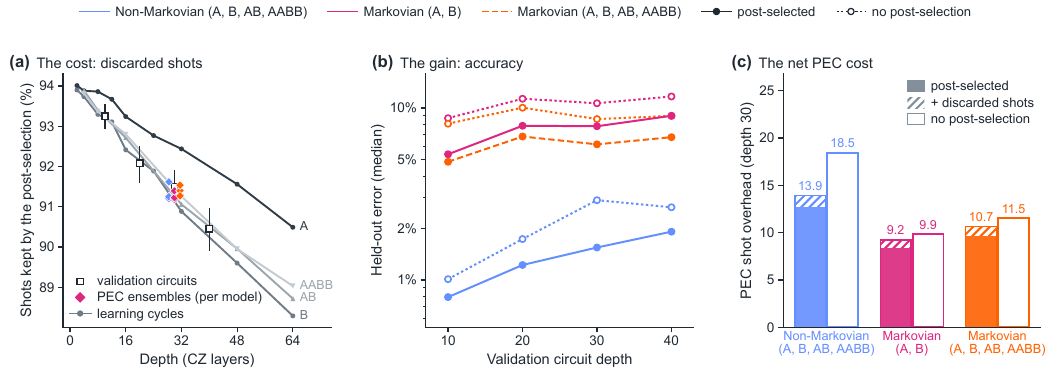}
    \caption{Cost and benefit of the edge post-selection (flip check). (a) Fraction of shots kept by the post-selection for each learning cycle, validation circuit, and PEC experiments as a function of depth. The fraction decreases linearly from $94\%$ at depth 2 to $88\%$--$90\%$ at depth 64. (b) Accuracy on the held-out circuits, given by the median of $\lvert \log(\text{data}/\text{model})\rvert$ over all $Z$ observables. We compare the held-out error with post-selection (filled markers, solid lines) and without post-selection (hollow markers, dotted lines). Post-selection improves every model at every depth. (c) Mean PEC shot overhead for the three depth-30 circuits, for models fitted with and without post-selection. With post-selection, the hatched part of each bar corresponds to the cost of the discarded shots, such that the full bar is the overhead divided by the fraction of kept shots. Even when including this cost, post-selection reduces the overhead of every model.}
    \label{sm:fig:post-selection}
\end{figure}

In Fig.~\ref{sm:fig:post-selection}, we see the cost and the benefit of the edge-based post-selection described in Sec.~\ref{sm:subsec:flip_check}, which discards every shot in which both qubits of at least one edge of the ring failed to flip in the post-check. The median errors of all models decrease when applying post-selection. Furthermore, while post-selection decreases the number of shots kept, it also reduces the PEC overhead, such that, accounting for post-selection itself, the total overhead is always smaller than without post-selection. In addition, using this technique, the non-Markovian PEC overhead is only $\sim 1.5 \times$ the Markovian overhead, compared to $\sim 2 \times$ without using it. For this comparison, we refit every model on the learning data without post-selection and evaluate it on the validation data without post-selection.

\section{Held-out validation}
\label{sm:sec:held-out_validation}

\subsection{Circuits and estimator}

To validate the learned noise models, we use 48 mirrored Clifford circuits that are not used in any of the fits. Each circuit applies $d/2$ forward CZ layers, each preceded by a layer of single-qubit gates in which an $H$ or $S$ gate is applied on each qubit with equal probability. The second half of the circuit simply consists of the inverse of the first half, applied layer by layer and such that the whole circuit implements the identity. For each depth $d\in\{10,20,30,40\}$, we generate 6 circuits in which the forward CZ layers alternate between $A$ and $B$ and 6 circuits in which they are drawn at random from $\{A, B\}$. We do this to verify that our method works for circuits of various structures. For all circuits, the CZ layers and measurements are Pauli twirled, and the twirling gates are merged with the single-qubit gates. Each circuit is executed with 100 randomizations of 100 shots each.

Because every shot measures all qubits in the $Z$ basis, each circuit gives access to the expectation values of all the 4095 $Z$ observables of the ring, i.e., of all the products of $I$ and $Z$ operators on its 12 qubits other than the identity. For each observable, we compute the expectation value from all the kept shots and divide it by the SPAM factor of its support, measured before the validation circuits. Its statistical error is obtained from the spread of the averages over the different randomizations. We compare these values with the predictions of each noise model, without SPAM errors. For our non-Markovian model, the prediction for such an observable $P$ is
\begin{equation}
    \langle P \rangle = \prod_t f_{\ell_t,b_t}^M \prod_{s \in \text{fluctuators}} \left[ 1-p_s + p_s \prod_{t \in T_s} f_{s, b_t}\right],
    \label{sm:eq:back_prop}
\end{equation}
where $f_{s,b_t}$ is the fidelity of the observable propagated through the circuit up to step $t$, $P_{b_t}$, and $T_s$ is the set of steps at which fluctuator $s$ acts, i.e., all the steps for a node fluctuator and the steps at which its CZ gate is applied for an edge fluctuator. 

The uncertainties of the quantities that we quote below, such as medians and fractions of observables, are one standard deviation. We obtain them with a bootstrap: for every circuit, we draw, with replacement, new sets of randomizations from the measured ones, recompute each quantity, and take the standard deviation of the results over 2000 such resamples. We resample the SPAM measurement in the same way. Since a single SPAM measurement normalizes all the validation circuits, each resample uses one resampled SPAM measurement for all of them. The predictions of the noise models are also uncertain, since the models are fitted to noisy learning data. We estimate this uncertainty from the 10 fits of Sec.~\ref{sm:sec:validation} at $\eta = 1$, which are fitted to simulated learning data with the noise of our experiment: we recompute each quantity with the predictions of each of these models, take the standard deviation of the results, and add it in quadrature to the bootstrap uncertainty.

\begin{figure}
    \centering
    \includegraphics[width=1.0\linewidth]{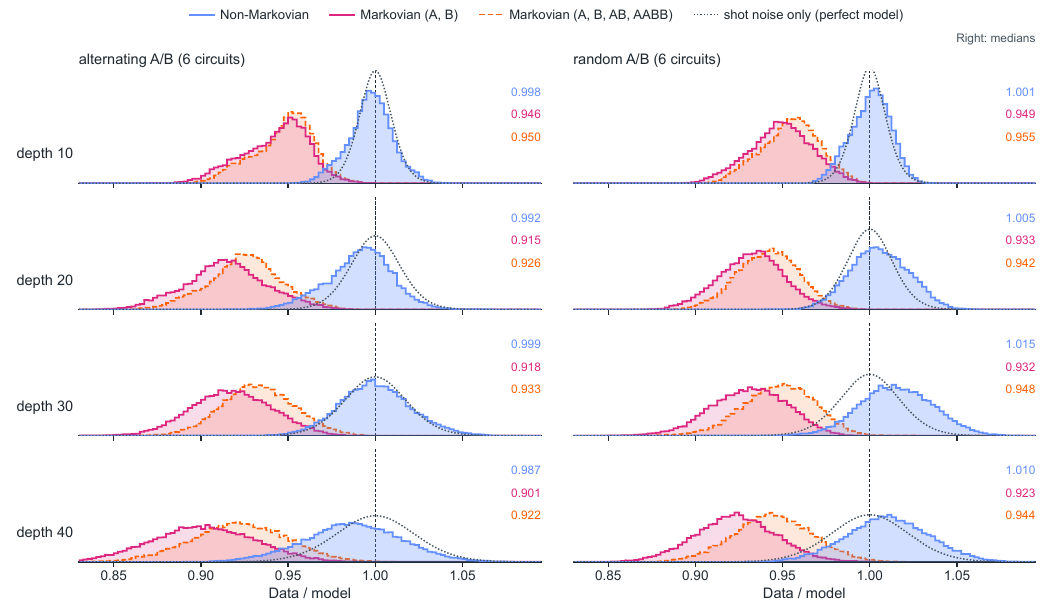}
    \caption{Held-out validation for each depth (rows) and type of layer sequence (columns), with 6 circuits and 4095 $Z$ observables per circuit in each panel. We show the distribution of the ratio between data and model for the non-Markovian model (blue) and Markovian models fitted on $A$ and $B$ (magenta) and on all four cycles (orange). The dotted line is the distribution expected for a perfect model, given the shot noise of each observable, and the numbers on the right of each row are the medians. Fig.~1(e) of the main text combines all of these distributions.}
    \label{sm:fig:held-out_validation}
\end{figure}

\subsection{Results by depth and sequence kind}
\label{sm:subsec:results_by_depth}

\begin{figure}
    \centering
    \includegraphics[width=0.5\linewidth]{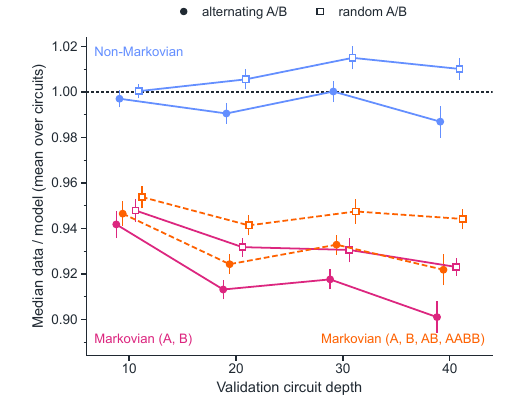}
    \caption{Depth dependence of the held-out validation. For each depth, we show the mean over circuits of the median ratio between data and model, for alternating (filled markers) and random (hollow markers) sequences of $A$ and $B$ layers. Error bars are the standard error of the mean over the 6 circuits. The non-Markovian model stays within 1.5\% of 1 at every depth. Both Markovian models underestimate the noise by 5-10\% and more so at larger depths.}
    \label{sm:fig:held-out_validation_depths}
\end{figure}

Figs.~\ref{sm:fig:held-out_validation} and \ref{sm:fig:held-out_validation_depths} show the comparison for each depth and each type of sequence. Over all 48 circuits and 4095 observables, the median ratio between data and model is $1.001 \pm 0.002$ for the non-Markovian model, and $(96.8 \pm 1.0)\%$ of the observables are predicted within 5\%. By contrast, the Markovian models fitted on $A$ and $B$ and on all four cycles have median ratios of $0.928 \pm 0.003$ and $0.941 \pm 0.002$, with only $(19.8 \pm 2.9)\%$ and $(35.0 \pm 3.4)\%$ of the observables within 5\% of the ideal value of~1.

The non-Markovian model is, however, not exactly at the shot noise limit, as indicated by the dotted curves. For alternating sequences, the median ratio between data and model varies between $0.987 \pm 0.007$ and $1.000 \pm 0.005$ depending on the depth, while it varies between $1.000 \pm 0.003$ and $1.015 \pm 0.005$ for random sequences, where the uncertainties are the standard errors over the 6 circuits, as in Fig.~\ref{sm:fig:held-out_validation_depths}. This is a difference of 2 to 3 standard errors at depth 20 to 40. This indicates that while our non-Markovian model captures many features of the noise present on the device, there are error mechanisms that it fails to model and could therefore be improved further. Nevertheless, this is still a significant improvement compared to both Markovian models.

\section{Fluctuators that switch during a circuit}
\label{sm:sec:switch}

In our model, the state of each fluctuator is sampled once per circuit execution and held fixed throughout it (Sec.~\ref{sm:subsec:model}). This quasistatic assumption is motivated by the observed presence, on various platforms, of noise that fluctuates slowly on the timescale of a circuit execution \cite{steckmann2025errormitigationshottoshotfluctuations,barron2026observableestimationabsenceclassical}. In this section, we test it against fluctuators that can also switch during a circuit. We show that a single learning curve cannot distinguish such switching from a change of the parameters of our model, such that our fit absorbs most of its effect, and that the remaining effect on the predictions for held-out circuits is linear in the switching probability and small.

\subsection{Switching model}
\label{sm:subsec:switchin_model}

We consider the simplest extension of our model in which the fluctuators can switch while keeping their activation probabilities. Between two consecutive CZ layers, an inactive fluctuator $j$ becomes active with probability $\epsilon p_j$, and an active one becomes inactive with probability $\epsilon(1-p_j)$. Equivalently, after each layer, the state of the fluctuator is redrawn with probability $\epsilon$, from the same distribution as at the beginning of the circuit. Each fluctuator is therefore active with probability $p_j$ at every step, as in our model. Our model corresponds to $\epsilon = 0$, while for $\epsilon = 1$ the states of the fluctuator are independent at every step, such that the noise becomes Markovian.

For a given observable, the factor of fluctuator $j$ in the prediction of Eq.~\eqref{sm:eq:back_prop}, $1-p_j + p_j \prod_{t \in T_j} f_{j,b_t}$, then becomes
\begin{equation}
    F_j(\epsilon) =
    \begin{pmatrix}
        1, 1
    \end{pmatrix}
    \Phi_{j,d} M_j \Phi_{j,d-1} \dots M_j \Phi_{j,1}
    \begin{pmatrix}
        1-p_j \\
        p_{j}
    \end{pmatrix}
    ,
    \quad 
    M_j
    =
    \begin{pmatrix}
        1 - \epsilon p_j && \epsilon  (1-p_j) \\
        \epsilon p_j     && 1- \epsilon (1-p_j)
    \end{pmatrix}
    \label{sm:eq:F_epsilon}
\end{equation}
where $M_j$ contains the transition probabilities of the fluctuator between two layers, and $\Phi_{j,t} = \mathrm{diag}(1, f_{j,b_t})$ multiplies the weight of its active state by its fidelity at the steps $t \in T_j$, while $\Phi_{j,t}$ is the identity at the other steps. For $\epsilon = 0, M_j$ is the identity and $F_j$ reduces to the factor of our model.

Since the fluctuators remain independent of each other, the prediction is still the product of the Markovian fidelities and of the factors $F_j$, which we compute exactly. To first order in $\epsilon$, we find
\begin{equation}
    \frac{\partial\mathrm{log} F_j}{\partial \epsilon} \bigg|_{\epsilon = 0} = - \frac{p_j (1-p_j)}{1-p_j + p_j f_{j, \leq d}} \sum_{k=1}^{d - 1} (1 - f_{j, \leq k})(1- f_{j,>k}),
    \label{sm:eq:dFdepsilon}
\end{equation}
where $f_{j, \leq k}$ and $f_{j, > k}$ are the product of the fidelities $f_{j,b_t}$ over the steps $t \in T_j$ with $t \leq k$ and $t > k $, respectively. Each term in the sum represents a switch between the steps $k$ and $k+1$, which only matters if the fluctuator damps the observable at some step before the switch, and at some step after it. Furthermore, each term is at most $1$ and the denominator is at least $1-p_j$, such that $\lvert \partial_{\epsilon} \mathrm{log} F_{j} \rvert \leq p_j (d-1)$: to first order, the switching of fluctuator $j$ changes the prediction for a circuit of depth $d$ by a relative amount of at most $\epsilon p_j (d-1)$.

\subsection{A single learning curve}
\label{sm:subsec:single_learning_curve}

On a single learning curve, switching cannot be distinguished from a change of the parameters of our model. Indeed, the matrices of Eq.~\eqref{sm:eq:F_epsilon} repeat with the period $T_c$ of the cycle, such that, at the depths $m$ that are multiples of $T_c$, $F_j$ is a sum of two exponentials in $m$ whose weights sum to 1. It therefore has the form of the factor $1-p_j + p_j (\overline f_{c,j,b})^m$ of Eq.~\eqref{sm:eq:model_fidelity}, multiplied by an exponential decay that the Markovian factor $(\overline f^M_{c,b})^m$ absorbs. For every $\epsilon$, a learning curve of the switching model is therefore exactly a learning curve of our model with different parameters. For instance, a node fluctuator damps a one-local observable on its qubit with the same fidelity $f$ after every layer, since the CZ gates do not change the Pauli of this observable on its qubit (Sec.~\ref{sm:subsec:cb}). To first order in $\epsilon/(1-f)$, the switching multiplies $\overline f^M_{c,b}$ by $1-\epsilon p_j$ and $f$ by $1-\epsilon(1-2p_j)$, and it replaces $p_j$ by
\begin{equation}
    p'_j = p_j - \epsilon p_j (1-p_j) \frac{1+f}{1-f}.
\end{equation}
The switching can therefore be traded for a change of the Markovian fidelity, of the fidelity of the fluctuator and of its activating probability. However, this trade differs between learning curves. The shift of $p_j$ depends on the fidelity $f$, which differs between observables, and an edge fluctuator of layer $A$ acts after every layer of cycle $A$ but only after every other layer of cycle $AB$, such that it has one opportunity to switch between two of its applications in the first case and two in the second. A single set of parameters can therefore only absorb the switching approximately for all the learning curves at once, which we quantify next.

\subsection{Effect on the predictions for held-out circuits}
\label{sm:subsec:effect_on_heldtout_circuits}

To quantify how much of the switching our fit absorbs, we take as the true model the non-Markovian model learned in the experiment, as in Sec.~\ref{sm:sec:validation}, now with every fluctuator switching with the same probability $\epsilon$. We compute its exact learning data for the cycles, observables and depths of the experiment, without shot noise. We refit our model to these data, starting from the true parameters and with the constraints of Step 1 of Sec.~\ref{sm:subsec:step-by-step_protocol}, weighting each data point by its experimental error bar. We also fit the two Markovian models of Sec.~\ref{sm:subsec:markov_baselines} to the same data. We then compare the predictions of each model with those of the true model for all 4095 $Z$ observables of the 48 held-out validation circuits.

\begin{figure}
    \centering
    \includegraphics[width=0.5\linewidth]{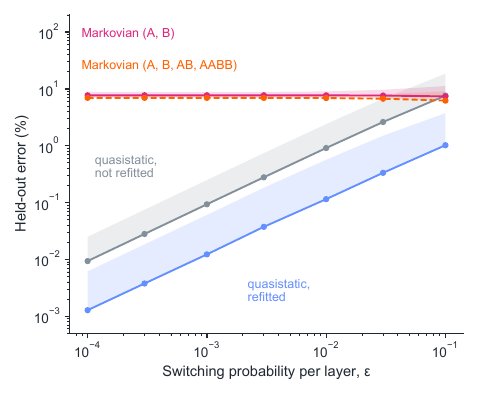}
    \caption{Effect of fluctuators that switch during a circuit on the predictions for held-out circuits. The true model is our learned model, with every fluctuator switching with probability $\epsilon$ per layer. We show the median of $\lvert \log(\text{model}/\text{truth}) \rvert$ over the $4095$ $Z$ observables of the $48$ validation circuits (lines and markers) and its range up to the $95$th percentile (shaded), for our quasistatic model refitted to the learning data of the true model (blue) and not refitted (gray), and for the Markovian models fitted to the same data on $A$ and $B$ (magenta) and on all four cycles (dashed orange). The refit absorbs most of the effect of the switching, such that the median error of the refitted model is about $0.1 \epsilon$.}
    \label{sm:fig:switching}
\end{figure}

The results are shown in Fig.~\ref{sm:fig:switching}. Without a refit, the switching changes the predictions of our model by a median of 0.91\% at $\epsilon = 0.01$. The refit absorbs most of this change. The median error of the refitted model is between $0.10\epsilon$ and $0.13 \epsilon$ over the whole range $10^{-4} \leq \epsilon \leq 0.1$. We see that while a finite switching probability would in general decrease the predictive ability of our quasistatic model, it still outperforms the Markovian one even at large values of~$\epsilon$.

\section{SPAM drift}
\label{sm:sec:spam-drift}

\begin{figure}
    \centering
    \includegraphics[width=1\linewidth]{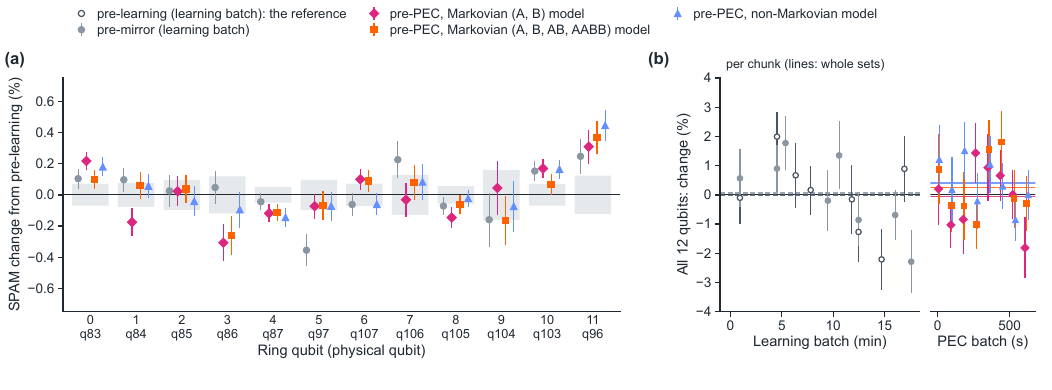}
    \caption{Drift of the SPAM factors with edge-based post-selection, relative to the SPAM factors measured before the learning circuits, which are used to normalize the learning data. (a) SPAM factor for each qubit for each complete SPAM measurement: before the validation circuits of the learning experiment, and before the PEC ensemble of each model. Gray bands show the uncertainty of SPAM factors measured before the learning circuits. All changes are below 0.5\%. (b) Combined SPAM factor of all 12 qubits, corresponding to the weight-12 observable, for each interleaved block of the learning experiment (minutes from 19:23 UTC) and of the PEC experiment (19:50:50 UTC). Horizontal lines correspond to the complete SPAM measurements.}
    \label{sm:fig:spam_drift}
\end{figure}

Because the SPAM factors divide all our expectation values, we measure them several times during the experiment: before the learning circuits, before the validation circuits, and before the PEC ensemble of each model. Fig.~\ref{sm:fig:spam_drift} shows how they change during the experiment. Compared to the SPAM factors measured before the learning circuits, the SPAM factor of every qubit changes by less than 0.5\%, the largest change being of $(+0.31 \pm 0.17)\%$ to $(+0.45 \pm 0.16)\%$ on qubit 11 (physical qubit 96) at the time of PEC. The combined SPAM factor of all 12 qubits, which corresponds to the weight-12 observable, fluctuates between the interleaved blocks by up to 2.3\%, which is at most 2.4 standard errors, while its value for each complete SPAM measurement changes by at most 0.4\%, which is less than its statistical error of 0.5\%. In short, every complete SPAM measurement is within 0.5\% of the one taken before the learning circuits. This is much less than the difference between the models in Sec.~\ref{sm:sec:held-out_validation}, where the medians of the two Markovian models are $(7.3 \pm 0.2)\%$ and $(6.0 \pm 0.1)\%$ below that of our model, so the drift of the SPAM errors does not affect our comparisons.

\bibliography{references}